\documentclass[12pt,a4paper]{article}
\usepackage[utf8]{inputenc}
\usepackage[T1]{fontenc}
\usepackage[margin=1in]{geometry}
\usepackage{amsmath,amssymb,amsthm}
\usepackage{microtype,enumitem,graphicx,xcolor,caption}
\usepackage[numbers]{natbib}
\usepackage[destlabel]{hyperref}

\definecolor{sea}{HTML}{006C69}
\hypersetup{
pdftitle={Optimal Cyclic Patrols for Min--Max Latency},
pdfauthor={Li-Hsuan Chen, Ling-Ju Hung, Peter Rossmanith},
colorlinks=true,
allcolors=sea,
bookmarksnumbered=true
}
\def\doi#1{\href{https://doi.org/#1}{\nolinkurl{doi.org/#1}}}
\def\arxivref#1{\href{https://arxiv.org/abs/#1}{arXiv~#1}}

\setlist{leftmargin=*,nosep}

\newtheorem*{informal}{Cyclicity}
\newtheorem{theorem}{Theorem}
\newtheorem{lemma}{Lemma}
\newtheorem{proposition}{Proposition}
\newtheorem{corollary}{Corollary}

\def\tsp{\operatorname{tsp}}
\def\CYC{\operatorname{CYC}}
\def\OPT{\operatorname{OPT}}
\def\eps{\varepsilon}
\def\notanchor#1{\leavevmode\phantomsection\label{not:#1}}

\title{Optimal Cyclic Patrols for Min--Max Latency}
\author{Li-Hsuan Chen\textsuperscript{1}\qquad
Ling-Ju Hung\textsuperscript{2}\qquad
Peter Rossmanith\textsuperscript{3}\\[.5ex]
{\small \textsuperscript{1}National Chung Cheng University, Taiwan}\\
{\small \textsuperscript{2}National Taipei University of Business,
Taiwan}\\
{\small \textsuperscript{3}RWTH Aachen University, Germany}}
\date{}

\begin{document}

\maketitle

\begin{abstract}
Can robots shorten the longest wait between visits to any site by
changing their routes over time?  We prove the cyclicity conjecture
of Afshani et~al.  For any number of identical robots in a finite
metric, an optimal patrol can always be organized into fixed teams.
Each team repeatedly follows a shortest tour of its assigned sites,
with the robots equally spaced and moving in the same direction.

Given a patrol of latency at most $L>0$, we use the latest recorded
visits to select one subtrajectory per robot.  Together they cover
all sites.  We close a walk by retracing a subtrajectory of duration
$L/2$ or by joining $m$ subtrajectories at revisited sites.  In the
latter case, their durations sum to $m$ gaps between paired visits,
each at most $L$.  The resulting closed walk takes at most $mL$
time units.  Spacing $m$ robots equally along it therefore guarantees
a visit to each site on the walk at least once every $L$ time units.

If $k$ robots visit every site in every closed window of length $L>0$
in $[0,(1+k/2)L]$, a cyclic patrol with $k$ robots can meet the same
deadline forever.  This bound is sharp even on a line.  For compact
sets in geodesic spaces, finite samples determine the optimum latency.
Equally spaced teams on closed curves attain it whenever it is finite.

Feasibility for two robots is NP-complete even on planar graphs of
maximum degree three and treewidth at most four with positive integer
edge lengths and deadline given in binary.  For rational distances,
subset convolution gives an exact algorithm in $2^n$ times a polynomial
in the input size, where $n$ is the number of sites.  We adapt earlier
approximations for cyclic tours and sweep coverage to unrestricted
patrols.  As Afshani et~al.\ observed, cyclicity yields a
polynomial-time approximation scheme for Euclidean patrolling when
the number of robots and the dimension are fixed.
\end{abstract}

\section{Introduction}
\label{sec:intro}

\begin{figure}[t]
\centering
\includegraphics{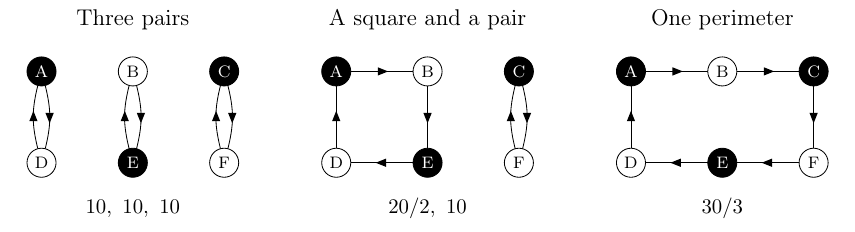}
\caption{Three ways to inspect the same six machines.
Filled circles mark the robots' starting positions.
Arrows indicate motion along grid edges, each of which takes five minutes.
We draw the two directions of a shuttle slightly apart.
The labels give the time between inspections in minutes on each route.}
\label{fig:factory}
\end{figure}

A factory has six machines and three inspection robots.
The machines stand in two rows of three (Figure~\ref{fig:factory}).
Travel between neighbors takes five minutes and inspections take no time.
The robots may start wherever they like and must keep inspecting
the machines indefinitely.  What is the smallest time $L$ for which
they can guarantee that every machine is inspected in every closed
time interval of length $L$, starting with $[0,L]$?

If each robot shuttles between two adjacent machines, it inspects each
one every ten minutes.  A lap of the perimeter takes thirty minutes,
so three equally spaced robots again inspect each machine every ten
minutes.

Could the robots shorten the longest wait by changing routes, reversing
direction, waiting, or taking over one another's work?
In this example, a counting argument shows that ten minutes is best.
Do fixed tours always suffice?

\begin{informal}[informal version of Theorem~\ref{thm:main}]
In any finite metric, identical robots can minimize the longest wait
by partitioning the sites into groups.  Each group has a fixed team
that follows a shortest tour in the same direction at equal spacing.
\end{informal}

Afshani et~al.~\citep[Conjecture~1]{AfshaniBBGLNRSWY2022} asked whether
such a \emph{cyclic} patrol always attains the optimum.
They proved this for two robots.
For $k\ge2$ robots, they showed that the best cyclic latency is at
most $2(1-1/k)$ times the unrestricted optimum.  For three robots,
this gives a factor of~$4/3$.
We prove equality of the best cyclic latency and the unrestricted
optimum for every total number of robots.
The factory also illustrates a limit of this conclusion.
Even when a cyclic patrol is optimal, other optimal patrols may never
repeat.

To see why ten minutes is best, center a window of just under ten minutes
on an inspection at least five minutes into the patrol.
The inspecting robot cannot reach another machine in either half of the
window.
The other two robots can each inspect at most two machines.
Thus at least one machine goes unvisited, even as the window length
approaches ten minutes.

The same example admits many other optimal schedules.
At time zero the robots occupy $A,C,E$.
In five minutes they can move to $B,D,F$ by any perfect matching along
grid edges.
They can choose a new matching every five minutes.
Each machine still gets a visit every ten minutes.
Thus a patrol can be optimal without ever repeating.

The \emph{latency} of a patrol is the least upper bound on all
waiting times at all sites, including the wait for the first visit.
The same upper bound on waiting time applies to every site.
We assume instantaneous visits, symmetric travel times, and free
initial positions.

Write $\tsp(S)$ for the length of a shortest closed tour through a set~$S$.
A team of $m$ equally spaced robots on this tour guarantees a wait of at
most $\tsp(S)/m$ at every site in $S$.
Incidental visits by other teams can shorten the actual wait.
Theorem~\ref{thm:main}, stated formally on page~\pageref{thm:main},
shows that minimizing the largest of these guarantees over all
partitions and team sizes gives the unrestricted optimum.
Thus it suffices to choose a partition of the sites and the number
of robots assigned to each group.

We call the time for which we observe a patrol its \emph{horizon}.
How long must this horizon be to guarantee that if $k$ robots meet
a deadline throughout that time, then $k$ robots can meet it forever?
Suppose that during the patrol they visit every site in every closed
time window of length $L>0$.
Theorem~\ref{thm:horizon}, stated formally on
page~\pageref{thm:horizon}, gives the exact answer
$$
  H=\left(1+\frac{k}{2}\right)L.
$$
Suppose three robots visit every site in every ten-minute window
during a 25-minute patrol.  Then three robots can meet the same
deadline forever, though they may need different starting positions
and routes.

Why 25 minutes?  For any shorter duration, one can place four sites
on a line so that three robots can meet the ten-minute deadline for
that long, yet no three robots can meet it forever.

For one robot, Afshani et~al.~\citep[Section~1]{AfshaniBBGLNRSWY2022}
showed how to extract a traveling salesman tour of length at most $L$
from the first $3L$ time units of an optimal infinite patrol of
latency~$L$.  Repeating the tour gives a patrol, so the optimal
latency equals the length of a shortest tour for the traveling
salesman problem (TSP).

Theorem~\ref{thm:horizon} requires only a finite patrol and halves
the observation time from $3L$ to $3L/2$.  If one robot meets
deadline~$L$ for that long, we can extract a tour of length at
most $L$ and repeat it forever.  No shorter observation window
suffices in general.

Given a graph with edge lengths and a deadline~$L$, can two robots
patrol the sites with latency at most~$L$?  Theorem~\ref{thm:width}
shows that this decision problem is NP-complete, even on connected
planar graphs of maximum degree three and treewidth at most four,
where every vertex is a site.  The edge lengths and the deadline
are positive integers given in binary.
For an $n$-vertex tree with a site at every vertex, Chen
et~al.~\citep{ChenHHY2026} prove cyclicity and give a feasibility test
that uses $O(n)$ arithmetic operations for any number of robots.

The set of sites can even be infinite.  Let $K$ be a compact set
in a geodesic space.  If $k$ robots can meet the same deadline on
every finite subset of $K$, they can meet it on all of~$K$.
Whenever the optimal latency is finite, equally spaced teams on
closed curves attain it (Theorem~\ref{thm:compact}).
Meeting deadline~$L$ for $(1+k/2)L$ time units again guarantees
that it can be met forever.  No shorter observation time suffices
for all compact sets (Corollary~\ref{cor:compacthorizon}).

For rational inputs we measure running time in the bit model unless
we explicitly count arithmetic operations.  Our Euclidean approximation
algorithms use a real-RAM with unit-cost arithmetic, square roots and
comparisons.  We state any additional assumptions where they arise.

Cyclicity gives a finite certificate of feasibility for any number
of robots.  Afshani
et~al.~\citep[Appendix~B of the full version]{AfshaniBBGLNRSWY2022}
showed how to discretize time for integral distances and deadlines.
For rational data, we can scale to integers and search a finite set of
states by recording each robot's position and how long each site has
waited.

Rational Euclidean coordinates can give irrational distances.
Afshani et~al.~\citep[Sections~2.2 and~5]{AfshaniBBGLNRSWY2022}
settled decidability in that case for two robots.
Our certificate specifies a cyclic order and a robot count for each
group.  For a rational deadline, this gives decidability for
rational Euclidean coordinates and NP membership for rational
distance matrices (Proposition~\ref{prop:np}).

For rational distance matrices, combining cyclicity with
Held--Karp dynamic programming~\citep{HeldK1962} and fast subset
convolution~\citep{BjorklundHKK2007} gives an exact $O^*(2^n)$
algorithm, where $O^*$ suppresses polynomial factors in the input
size (Proposition~\ref{prop:fast}).

For approximation, we build on an observation of Afshani
et~al.~\citep[Section~5]{AfshaniBBGLNRSWY2022}.  They noted that
a proof of their cyclicity conjecture would lead to
a polynomial-time approximation scheme for Euclidean patrolling
with a fixed number of robots in fixed dimension.  They developed
an elegant approach to transferring approximation guarantees for
TSP to cyclic patrols~\citep[Theorem~9]{AfshaniBBGLNRSWY2022}.
Their key idea is to combine nearby sites into a bounded number
of blocks before searching for a suitable partition.

We use their separation argument and allow each group to be
an arbitrary union of blocks.  This additional freedom plays an
important role in establishing the approximation guarantee, as
illustrated in Appendix~\ref{sec:mst}.  Combining this approach
with the cyclicity theorem and a Euclidean TSP scheme, we obtain even
a randomized efficient polynomial-time approximation scheme
(EPTAS) for unrestricted patrols on the real-RAM for fixed $k$ and
fixed dimension.
Corollary~\ref{cor:euclidean} and the discussion after it give the
running times for both randomized and deterministic algorithms.

For arbitrary $k$ and rational distances, we give a polynomial-time
algorithm with approximation ratio $4k/(k+1)$
(Theorem~\ref{thm:mstapprox}).  We compute a minimum spanning tree
and find an optimal patrol on it using the algorithm of Chen
et~al.~\citep{ChenHHY2026}.  To compare the two optima, we cut the
tree into components and follow the tours of an optimal cyclic
patrol in the original metric.  Each time a tour crosses between
components, we charge the crossing to the component it enters.
For $k<n$, the same analysis improves the approximation guarantee
from $4$ to $4k/(k+1)$ for the 2022 version of
CoCycle~\citep{GaoFWC2022}, introduced in~\citep{GaoZFWC2016}.
For $k\ge n$, stationing a robot at each site gives latency zero.

We now return to the question raised by the factory example.
Can robots that change their routes ever achieve a shorter maximum
wait between inspections than the best patrol on fixed tours?

Our main result answers this question in the negative.  We prove
the cyclicity conjecture of Afshani et~al.\ by showing that every
deadline achievable by an arbitrary patrol is also achievable by
a cyclic patrol.
We sketch the proof here and give the full argument in
Section~\ref{sec:idea}.

Consider an arbitrary patrol meeting deadline~$L$.
Record the first $L$ time units of each robot's motion.
Every site has received a visit.  At each site mark the latest
recorded visit, including all ties.  As we extend the histories,
a later visit replaces the earlier marks at its site.  We want one
subtrajectory per robot so that together they cover all final
marks.  Each ends where its recorded history ends.  To form closed
walks, we match the starts to the ends.

Initially no start has a partner.  Choose a robot whose start is
unmatched.  If the last $L/2$ time units of its recorded history
contain all its marks, keep just that part and match the start to
the robot's own end.  Following that part and retracing it
gives a closed walk of duration~$L$.

Otherwise, start the subtrajectory at the robot's earliest mark,
say at site~$v$ at time~$p$.  Some robot visits $v$ again by
time $p+L$.  Since $p$ is the latest recorded visit time at $v$
across all robots, this later visit lies beyond the visiting
robot's recorded history.  Extend that history to the later visit
and match the chosen start to this new end at $v$.
The same robot may make both visits.

What if the chosen end already has a partner?  We replace the old
match and reconsider the displaced start.  We update the marks
after each step and continue until every start has a partner.

Why must this process end?  Section~\ref{sec:idea} shows that
we can always choose the later visit from a finite set of times
fixed in advance.  Each extension strictly increases one robot's
end time, so there can be only finitely many extensions.
Every other step matches a robot's start to its own end for
retracing.  Since that start was free, this step cannot displace
an earlier match of this kind.  Thus at most $k$ such steps can
occur in a row.

The closed walks cover every site because they contain all final
marks.  On a walk joining $m$ subtrajectories at revisited sites,
the durations sum to $m$ differences between paired visit times.
Each is at most $L$, so the walk takes at most $mL$ time units.

Section~\ref{sec:history} reviews the history of the conjecture and
related work.  We define the model in Section~\ref{sec:model} and
prove cyclicity in Section~\ref{sec:idea} using only the first
$(1+k/2)L$ time units.  Section~\ref{sec:horizon} shows why a
shorter horizon need not suffice.  Sections~\ref{sec:algo}
and~\ref{sec:discussion} give algorithms and extensions.
We conclude with open questions in Section~\ref{sec:questions}.

\section{History and related work}
\label{sec:history}

\subsection{The cyclicity conjecture and earlier patrol models}

Afshani, de Berg, Buchin, Gao, L\"offler, Nayyeri, Raichel, Sarkar, Wang,
and Yang~\citep{AfshaniBBGLNRSWY2022} formulated the conjecture in 2022.
Their earlier square example~\citep[Figure~1]{AfshaniBBGLNRSWY2021}
illustrates the same freedom as the six-machine example in
Section~\ref{sec:intro}.  Two robots start at opposite corners of a
unit square.  At each step, both robots traverse horizontal edges or
both traverse vertical edges.  Either choice takes them to the other
pair of corners in one time unit, so each corner receives a visit
every two time units.

In the factory example, we can similarly choose between two fixed
matchings every five minutes.  Each infinite sequence of choices
gives a different optimal schedule.  Thus even this single instance
with rational travel times admits uncountably many optimal schedules,
although only countably many have finite descriptions.

A simple construction turns any patrol of latency~$L$ into a cyclic
patrol with the same number of robots and latency at most~$2L$.
Observe the team for $L$ time units.
All sites receive a visit.
Each robot can retrace its route, giving a closed walk of length at most
$2L$.
Assign each site to one walk that visits it.  For each nonempty group
of assigned sites, choose a shortest tour.  Its length is at most~$2L$,
since the walk visits every site in the group.  Assign any spare
robots to these tours and space the robots on each tour equally.

Afshani et~al.~\citep[Theorem~2]{AfshaniBBGLNRSWY2022} improved the factor
to $2(1-1/k)$ for $k\ge 2$.
They start with a common window, shrink the intervals of individual
robots, and use shortcuts to connect the resulting
subtrajectories~\citep[Section~3]{AfshaniBBGLNRSWY2022}.
The resulting graph determines which subtrajectories can form
closed routes.
Their bound proves cyclicity for two robots.
For three robots, it leaves a factor of $4/3$.
The one-robot case already follows from the equivalence with TSP.

Like Afshani et~al., we select one interval per robot.  The key
difference is that we allow these intervals to extend beyond the
initial window so that we can join subtrajectories at return visits
to the same site.

The idea of assigning teams of robots to tours predates the conjecture.
\notanchor{idleness}%
In the patrolling literature, the time since the last visit to a site is
often called its \emph{idleness}.
Chevaleyre~\citep{Chevaleyre2004} analyzed worst-case idleness and the
relation between patrolling and tours.

\notanchor{multipartition}%
Agmon, Urieli and Stone~\citep{AgmonUS2011} proposed the
\emph{MultiPartition} strategy.  They divide the vertices among cyclic
paths and assign a team to each path.  Gao
et~al.~\citep{GaoZFWC2016,GaoFWC2022} studied the same choice of cycles
and
team sizes in cooperative sweep coverage.  Their objective is the
largest ratio of cycle length to team
size~\citep[Definition~6]{GaoFWC2022}.
\notanchor{mixed}%
Scherer, Schoellig and Rinner~\citep[Definitions~2 and~3]{SchererSR2022}
formulated the same objective for disjoint tours under the name
\emph{minimum idleness mixed strategy patrolling}.  They gave a
mixed-integer linear program and studied a variant with connectivity
constraints that allow robots on different tours to exchange data.
The question in the cyclicity conjecture is whether arbitrary trajectories
can improve on the best such assignment.

\notanchor{refresh}%
Pasqualetti, Franchi, and Bullo~\citep{PasqualettiFB2012} studied
cooperative patrolling on roadmaps over a finite time interval.
They use \emph{refresh time} for the longest wait between visits and
reserve \emph{latency} for a communication objective.
When the roadmap is a tree, they show that finding an optimal patrol
reduces to choosing which edges to leave unused and how many robots to
assign to each resulting
subtree~\citep[Problem~2 and Lemma~4.3]{PasqualettiFB2010}.
For the finite horizon they consider, their algorithm computes an
optimal patrol in $O((k-1)!\,n)$
time~\citep[Lemma~VII.3 and Theorem~VII.4]{PasqualettiFB2012}.

For infinite patrols on trees with positive edge lengths and every
vertex monitored, Chen, Hon, Hung, and
Yang~\citep[Theorem~1 and Section~3.3]{ChenHHY2026} show that an
optimal patrol can be obtained by deleting edges and assigning a
team to each remaining component.  On a component of total edge
length $w$, a team of $m$ robots equally spaced on a depth-first
tour achieves latency $2w/m$.  Robots assigned to a singleton stay
there.  We use their tree algorithm in Section~\ref{sec:mstapprox}
to approximate the optimum in general metrics.

For rooted stars, Hsu~\citep[Abstract]{Hsu2024} reports an $O(n\log n)$
algorithm that enumerates candidate latencies and finds the optimum.
For stars with sites at the leaves, Chen et~al.~\citep{ChenHHHWY2025}
report the same running time for finding an optimal patrol.
For sites of equal priority on a line, Afshani
et~al.~\citep{AfshaniBBGLNRSWY2021} showed that one can partition the sites
into consecutive sets and have one robot shuttle between the extremes of
each set.
For a general finite metric, we cannot assume that the sites can be
grouped in either of these ways.

\subsection{One robot per tour}

If each tour has just one robot, the objective becomes the length of
the longest tour.  This is the \emph{min--max $k$-cycle cover} problem.
In our patrol model, several robots may share a tour, so the tour
guarantees a gap of at most its length divided by the team size.
For $k\ge n$, singleton tours give value zero in both problems.

For metric min--max $k$-cycle cover, Yuan
et~al.~\citep[Lemma~2 and Theorem~2]{YuanCLZ2022} compute shortest
tours for all nonempty subsets in $O^*(2^n)$ time and solve the
partition problem in $O^*(3^n)$ time.

Jorati~\citep[Theorem~8]{Jorati2013} and Xu, Liang and Lin~\citep{XuLL2015}
gave $(16/3+\eps)$-approximations for unrooted min--max $k$-cycle cover
in metric spaces.  Yu and Liu~\citep{YuL2016} obtained a factor of $5$.
In the language of sweep coverage, Gao et~al.~\citep[Theorem~2]{GaoFWC2018}
give a bound of $5-2/(n-k+1)$ for $k<n$.

Setting all monitoring times to zero in the surveillance problem
of Guo et~al.~\citep[Theorem~1]{GuoPXLJXYW2022} gives a
$13/3$-approximation for unrooted cycle cover for fixed $k$.
Farbstein and Levin~\citep{FarbsteinL2015} gave a parameterized
$(4+\eps)$-approximation algorithm for unrooted cycle cover.
For each fixed $\eps>0$, its running time is bounded by a function
of~$k$ times a polynomial in the input size.

For shortest-path metrics of unweighted graphs, Yu and
Liu~\citep{YuL2025} obtain a factor of $10/3$.
Even on these metrics, approximation within any constant factor below
$3/2$ is NP-hard when $k$ is part of the input~\citep{YuL2019,YuL2025}.

Wen-Yu Chen and Li-Hsuan Chen~\citep{ChenC2026} study min--max cycle
cover under a restricted $\beta$-triangle inequality.  Chang and
Chen~\citep{ChangC2026} study capacity-aware patrol scheduling in
sharpened metrics.

\subsection{Cyclic patrols need not be periodic}

\notanchor{periodic}%
Write $f_i(t)$ for the position of robot~$i$ at time $t$.
A patrol is \emph{periodic} if some $T>0$ satisfies
$f_i(t+T)=f_i(t)$ for every robot~$i$ and every $t\ge0$.
It is \emph{eventually periodic} if this equality holds for all
sufficiently large $t$.

Mallya, Sinha and Vachhani~\citep[Section~3.2 and Theorem~3]{MallyaSV2025}
show that when an optimum exists, recurrent patrols can approach it
arbitrarily closely.  Their construction repeats a finite segment,
allowing the robots to exchange roles at each repetition.  After
finitely many repetitions the permutation of the robots returns to
the identity, so the resulting patrol is periodic.

For weighted monitoring on networks, Wang
et~al.~\citep[Theorems~1--3]{WangWHGD2026} prove that an optimum exists,
that its value is independent of the length of the initial transient
excluded from the objective, and that eventually periodic strategies
can approach it arbitrarily closely.  For equal priorities on finite
graphs with positive edge lengths, Chen
et~al.~\citep[Lemma~2]{ChenHHY2026} show that if some patrol has
latency strictly below $L$, then so does a periodic patrol.  They
use this step before applying their tree argument.  Our proof needs
no such reduction to periodic patrols.

Cyclicity and periodicity impose different requirements.  In a cyclic
patrol the robots of each moving team follow a common shortest tour
at unit speed, equally spaced and in the same direction.
Different teams may have incommensurable lap times.  For example,
two one-robot shuttles on disjoint pairs at distances $1$ and
$\sqrt{2}$ have periods $2$ and $2\sqrt{2}$, with no common period.

As Chen et~al.~\citep[Section~5]{ChenHHY2026} observe for tree tours,
one can synchronize the teams by slowing them down.  Consider any
assignment of value at most $L>0$.  Give each moving team of $m$
robots on a shortest tour of length $\ell$ speed
$$
  \frac{\ell}{mL}\le 1.
$$
Each lap now takes $mL$ time units, and the team passes each tour
position every $L$ time units.  Since all lap times are integer
multiples of $L$, the patrol is periodic.  If any team slows down,
the resulting patrol no longer satisfies our unit-speed definition
of cyclicity.

\subsection{Priorities and approximation}

\notanchor{bamboo}%
Alamdari, Fata and Smith~\citep{AlamdariFS2014} studied monitoring with
site priorities.  G\k{a}sieniec et~al.~\citep{GasieniecJKLLMR2024}
study the case of one robot with travel times under the name
\emph{continuous Bamboo Garden Trimming}.  Each growth rate plays
the role of a site weight.  Afshani et~al.~\citep{AfshaniBBGLNRSWY2021}
considered weighted multi-robot patrolling, and Chen, Hung and
Klasing~\citep{ChenHK2024} used multiclass minimum spanning forests for
approximation.  Asghar, Sundaram and Smith~\citep{AsgharSS2025} also
study maximum weighted latency for a fixed number of robots that must
periodically return to a depot to recharge.

In a research note, Sahraei~\citep{Sahraei2026} reports
joint work with Shang-En Huang showing NP-hardness on trees for each
fixed $k$ when priorities vary.  For $k=1$ the construction uses a
star whose center has its own deadline.
Section~\ref{sec:weighted} gives a weighted instance in
which one robot can improve on every shortest tour by repeating a longer
walk.

For the uniform problem, Afshani et~al.~\citep[Theorem~9 and
Corollary~10]{AfshaniBBGLNRSWY2022} proposed using a TSP approximation
algorithm to approximate the best cyclic patrol.
Their approach first combines nearby sites into a small number of blocks.
For Euclidean sites in fixed dimension and a fixed number $k\ge2$ of
robots, Afshani et~al.~\citep[Theorem~11]{AfshaniBBGLNRSWY2022}
stated that their algorithm produces a patrol whose latency
is at most $2(1-1/k)+\eps$ times the minimum latency over all patrols,
including those in which robots change their routes.
They observed that cyclicity would give a polynomial-time
approximation scheme in this
setting~\citep[Section~5]{AfshaniBBGLNRSWY2022}.
In Section~\ref{sec:algo}, we show how to obtain such a scheme by
allowing each team to patrol an arbitrary union of blocks.
Appendix~\ref{sec:mst} explains why the choice of unions matters.
A near-optimal group can be disconnected in a minimum spanning tree.
Allowing arbitrary unions preserves the guarantee with a different
dependence on $k$ and $\eps$.

\section{The patrol model and the cyclicity theorem}
\label{sec:model}

\subsection{Trajectories and visits}

\notanchor{metric}%
Let $(P,d)$ be a nonempty finite metric space with $n$ sites.
Following Afshani et~al.~\citep[Section~2.1]{AfshaniBBGLNRSWY2022}, replace
every edge $uv$ of the complete graph on $P$ by an interval of length
$d(u,v)$.
Identify common endpoints and give the resulting space $X$ its
shortest-path metric.
The triangle inequality ensures that distances between sites have their
original values.
We write $d$ for the distance on $X$ as well.

\notanchor{robots}%
Let $[k]=\{1,\ldots,k\}$, where $k\ge1$.
Unless we specify a finite duration, a patrol is infinite.
It consists of maps $f_i\colon [0,\infty)\to X$, one per robot,
satisfying
\begin{equation}\label{eq:speed}
  d(f_i(s),f_i(t))\le \lvert t-s\rvert,
  \qquad i\in[k],\quad s,t\ge0.
\end{equation}
The maps are continuous.
Robots may wait, reverse direction, meet, or pass each other.
\notanchor{visits}%
A site~$v$ receives a visit whenever a robot occupies $v$.
Its set of visit times is
$$
  V_v=\bigcup_{i=1}^k f_i^{-1}(\{v\}).
$$
The set $V_v$ is closed as a finite union of closed sets and may
contain intervals.

\notanchor{latency}%
The latency of the patrol $f=(f_1,\ldots,f_k)$ is
$$
  \lambda(f)=\max_{v\in P}\sup\bigl(\{0\}\cup
  \{\,t-s\mid 0\le s<t,\ (s,t)\cap V_v=\varnothing\,\}\bigr).
$$
This definition counts the initial wait for the first visit.
The zero in the supremum gives a continuously occupied site latency zero.
\notanchor{opt}%
Let $\OPT_k(P)=\inf_f\lambda(f)$.
The infimum is finite since one robot can repeat a tour through all sites.

\begin{lemma}[Window criterion]
\label{lem:windows}
For $L>0$, a patrol has latency at most $L$ if and only if each closed
interval $[t,t+L]$, $t\ge0$, contains a visit to each site.
\end{lemma}

\begin{proof}
Any open interval of length greater than $L$ contains a closed interval of
length $L$.
Conversely, suppose that $[t,t+L]$ misses $v$.
Since $t+L$ lies outside the closed set $V_v$, some interval to its right
also misses $v$.
Thus there is an open gap starting at $t$ of length greater than $L$.
\end{proof}

The distinction between open and closed intervals matters.
A site visited exactly once every $L$ time units can be absent throughout
an open interval of length $L$.

\notanchor{asymptotic}%
For $T\ge0$, let $f_i^T(t)=f_i(T+t)$.  The \emph{asymptotic latency}
of $f$ is $\inf_{T\ge0}\lambda(f^T)$.  Ignoring an initial part of
the patrol leaves the optimum unchanged, as in Wang
et~al.~\citep[Theorem~2]{WangWHGD2026}.  By Lemma~\ref{lem:windows},
the asymptotic latency is the infimum of the lengths $L>0$
for which every sufficiently late window of length $L$ covers all
sites.  Each tail $f^T$ is itself a patrol, and $f^0=f$.  Hence
$$
  \OPT_k(P)\le\inf_{T\ge0}\lambda(f^T)\le\lambda(f).
$$
Taking the infimum over $f$ proves the claim.

\subsection{The finite minimization problem}
\label{sec:finite}

\notanchor{tsp}%
For a nonempty set $S\subseteq P$, let $\tsp(S)$ be the minimum, over
cyclic orders of its sites, of the sum of the distances between
consecutive sites, including the return to the first site.
For a singleton this sum is zero.
For two sites it is twice their distance.
The triangle inequality implies that any closed walk visiting all of $S$
has length at least $\tsp(S)$.
Indeed, choose one occurrence of each site on the walk and connect
successive chosen occurrences directly.

\notanchor{assignment}%
An \emph{assignment} partitions $P$ into nonempty groups $S_1,\ldots,S_r$
and allocates $m_j$ robots to group $S_j$.
The counts are positive integers summing to $k$.

\notanchor{solution}%
A \emph{solution} also specifies a cyclic order for each group.
Let $\ell_j$ be the length of the resulting tour of $S_j$.
We distinguish the two values
$$
  \begin{aligned}
  \text{assignment value} &= \max_j\frac{\tsp(S_j)}{m_j},\\[4pt]
  \text{solution value} &= \max_j\frac{\ell_j}{m_j}.
  \end{aligned}
$$
The assignment value is the minimum solution value over all choices
of cyclic orders for the given assignment.  The two values agree
whenever all chosen tours are shortest.
Minimizing over assignments gives the \emph{cyclic value}
\begin{equation}\label{eq:cyc}
  \CYC_k(P)=
  \min_{\substack{P=S_1\mathbin{\dot\cup}\cdots\mathbin{\dot\cup} S_r,\\
  S_j\ne\varnothing,\ m_j\in\mathbf{Z}_{>0},\ \sum_{j=1}^r m_j=k}}
  \max_{1\le j\le r}\frac{\tsp(S_j)}{m_j}.
\end{equation}
\notanchor{cyclic}%
To obtain a \emph{cyclic patrol} from an assignment, place the $m_j$
robots at equal intervals of arc length on a shortest tour of $S_j$.
Have them move at unit speed in the same direction.
If the length is $\ell>0$, the robots pass each fixed tour position at
time intervals of $\ell/m_j$.
For a singleton, they simply stay at its site.
Team~$j$ alone thus guarantees that no gap at a site in $S_j$ exceeds
$\tsp(S_j)/m_j$.

The equal-spacing argument also applies to tours that are longer
than shortest tours.  For any solution, the resulting patrol satisfies
$$
  \begin{aligned}
  \text{assignment value} &\le \text{solution value},\\
  \text{actual latency} &\le \text{solution value}.
  \end{aligned}
$$
\notanchor{incidental}%
Incidental visits, including those by other teams, can reduce the
actual latency even below the assignment value.

Choosing shortest tours for an assignment of minimum value gives
\begin{equation}\label{eq:easy}
  \OPT_k(P)\le \CYC_k(P).
\end{equation}
If starts at sites are required, each robot can wait at its first
scheduled site until its prescribed arrival time and then follow the tour.
This preserves every scheduled site visit.
Throughout the paper we use the evenly spaced initialization.

\begin{theorem}[Cyclicity, proof on page~\pageref{proof:main}]
\label{thm:main}
For every finite nonempty metric space $P$ and every integer $k\ge1$,
$$
  \OPT_k(P)=\CYC_k(P).
$$
Consequently, the infimum over arbitrary infinite patrols is attained by a
cyclic patrol.
\end{theorem}

Appendix~\ref{sec:octagons} gives a planar example in which the
optimal division changes from two teams to one as three octagons
move apart.

The lower bound on latency uses only distances and~\eqref{eq:speed}.
It holds in any ambient metric space that preserves the distances
between sites.  For the upper bound it suffices that each pair of
sites admits a shortest path.  This holds in Euclidean space and
on finite connected networks with positive edge lengths, even when
only some vertices are sites.  Incidental visits along these paths
can only improve the latency.  Thus Euclidean sites have the same
optimum for free motion in $\mathbf{R}^d$ and for motion on the
metric graph.

Consider the four sites $0,1,4,5$ on the real line.  Give one robot
the pair $\{1,4\}$ and two robots the pair $\{0,5\}$.  The assignment
has value
$$
  \max\{6,10/2\}=6.
$$
On the real line, the two robots traveling between $0$ and $5$ also
pass through $1$ and $4$.  They alone visit every site at least once
every five time units.  Since consecutive visits to $0$ are exactly
five time units apart, the patrol has latency five.

On the complete metric graph, the direct edge from $0$ to $5$
contains neither interior site.  If both teams use their direct
edges, the same assignment gives a patrol of latency six.

\section{The cyclicity conjecture is true}
\label{sec:idea}

\notanchor{finite-patrol}%
A \emph{finite patrol} of duration $T$ consists of $k$ robot
trajectories $f_i\colon[0,T]\to X$ satisfying the speed
bound~\eqref{eq:speed} on this interval.
The team meets deadline $L>0$ if every closed window of
length $L$ contained in $[0,T]$ contains a visit to every site.
For $T<L$ the condition is vacuous.  Otherwise it includes the first
and last windows.

\begin{proposition}[From visits to tours, proof on
page~\pageref{proof:latest}]
\label{prop:latest}
Let $H=(1+k/2)L$.  If $k$ robots meet deadline $L$ on $[0,H]$,
then $\CYC_k(P)\le L$.
\end{proposition}

Fix such a finite patrol.  We will keep one subtrajectory per robot
and form closed walks from them.  There are two requirements.
Together the subtrajectories must cover $P$, and each walk built
from $m$ of them must take at most $mL$ time units.  This second bound lets
us give that walk exactly $m$ robots, regardless of the lengths
of the other walks.  Section~\ref{sec:example} illustrates the
construction with three robots.

\subsection{The latest recorded visits}

\notanchor{history}%
The patrol stays fixed throughout the construction.  The \emph{history}
of robot~$i$ is the part of its trajectory we have recorded so far,
from time zero to time $b_i$.  Initially $b_i=L$ for every robot.
To \emph{extend} a history, we increase $b_i$ and record the next part
of the same trajectory.  The histories can therefore end at different
times.

We represent a recorded visit by a pair $(i,t)$, where $i$ is the
robot and $t$ is the visit time.  The site is $f_i(t)$.
For each site~$v$, let $p_v$ be the latest time at which any robot
visited $v$ in its recorded history.
$$
  p_v=\max\{\,t\mid 0\le t\le b_i,\ f_i(t)=v
  \text{ for some }i\in[k]\,\}.
$$
The maximum exists because the first window guarantees a visit and
the set of recorded visit times is a finite union of compact sets.

A \emph{mark} for $v$ is a pair $(i,p_v)$ with $p_v\le b_i$ and
$f_i(p_v)=v$.  We mark all such pairs.  Thus each site has one
latest recorded visit time but may have several marks.

To find a visit to $v$ strictly after $p_v$, we consider a
window starting slightly later than $p_v$.

\begin{lemma}[A later visit]\label{lem:later}
Let $H$ be the end time of a finite patrol that starts at time zero.
Let $L>0$ and suppose that the robots visit every site in every
closed window of length $L$ contained in $[0,H]$.
If $0\le p<H-L$, every site receives a visit in $(p,p+L]$.
\end{lemma}

\begin{proof}
Suppose that $(p,p+L]$ misses a site~$v$.  Since the visit set
is closed and $p+L<H$, there is an $\eps>0$ such that
$[p+L,p+L+\eps]$ lies in $[0,H]$ and still misses $v$.
Then the closed window $[p+\eps,p+L+\eps]$ misses $v$ as well.
\end{proof}

The strict inequality matters.  For one robot, $H=3L/2$.
It can wait at one of two sites at distance $L/2$ until time
$L/2$, reach the other at time $L$ and stay there.  This meets
the deadline, yet the last visit to the first site is at $H-L$.

\subsection{Which subtrajectories to keep}

\notanchor{subtrajectory}%
Initially we have a recorded history for each robot, but no start
times have been chosen.  We match the $k$ starts to the $k$ ends
one at a time.  When we match start~$i$, we choose its time $a_i$.
While this match holds, we call the restriction of $f_i$ to
$[a_i,b_i]$ \emph{subtrajectory~$i$}.  If the match is displaced,
we discard the choice of $a_i$ and keep the entire history.

A pair $(i,j)$ matches start~$i$ to end~$j$.  For a \emph{revisit},
we read the pair in reverse order when traversing the closed walk,
first $j$, then $i$.  Indeed, subtrajectory~$j$ ends at the site
where subtrajectory~$i$ begins.  Although the two visits occur at
different times in the original patrol, we can join them without
waiting.

For a \emph{return}, $i=j$, and we follow subtrajectory~$i$ and
then retrace it.

\begin{figure}[p]
\centering
\includegraphics{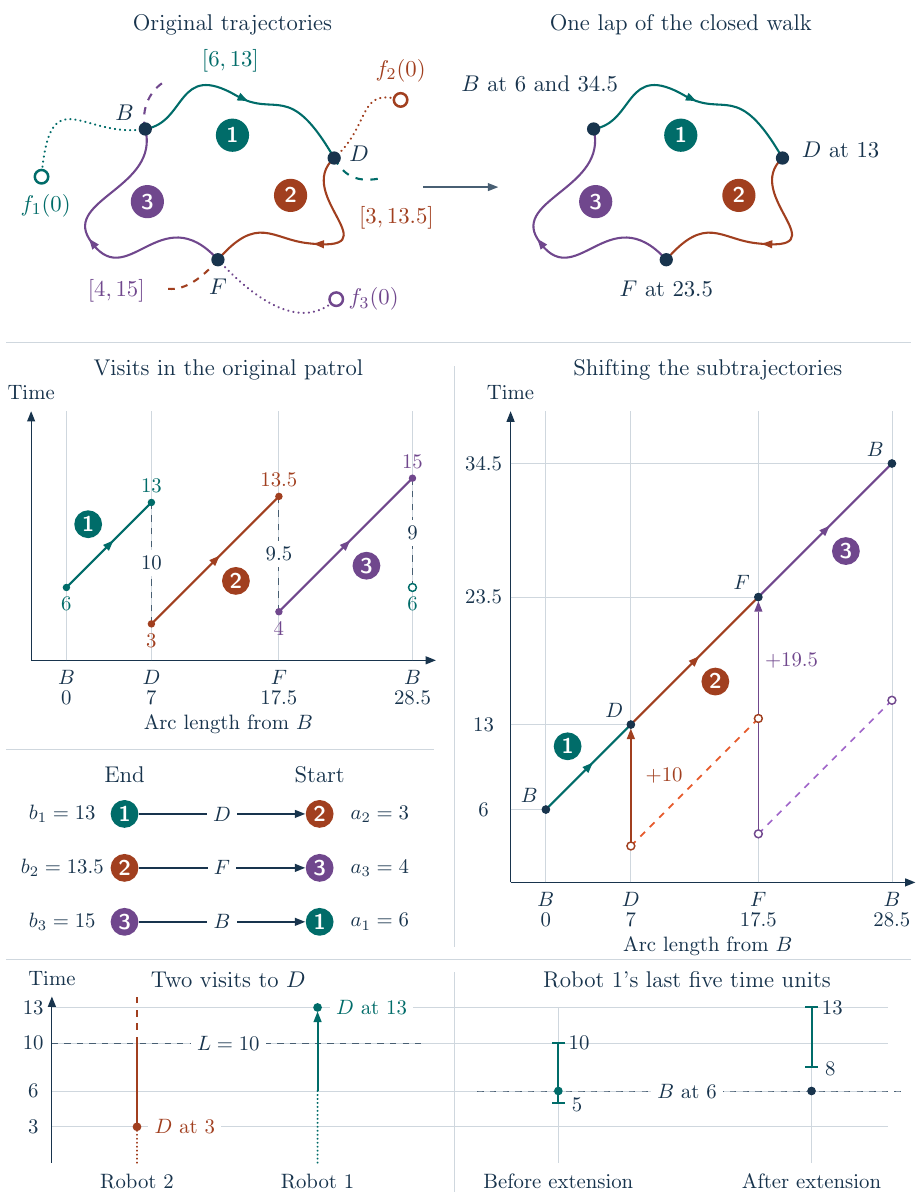}
\caption{From three trajectories to one closed walk.
The solid arcs above meet at sites visited at different times.
The vertical gaps show the time differences.  The open circle at $B$
repeats the visit at time $6$.  Shifting the dashed diagonals up by
$10$ and $10+9.5$ gives one lap of duration $28.5$.
Below, matching the visits to $D$ extends robot~1's history from $10$
to $13$, so its last five time units now miss the visit to $B$.}
\label{fig:piece-match}
\end{figure}

Figure~\ref{fig:piece-match} illustrates the construction for three
robots.  The top row shows how three subtrajectories form a closed
walk.  The middle panels show how their visit times change when we
join them.  The bottom row illustrates how we choose a match and
why it can displace an earlier one.

Start with the bottom-left panel.  We initially record each robot's
trajectory up to time~$10$.  We mark robot~2's visit to $D$ at
time~$3$ and choose this visit as the start of subtrajectory~2,
so $a_2=3$.  Which history can end at $D$?  Looking beyond
time~$10$, we find that robot~1 reaches $D$ at time~$13$.
We therefore extend its history to $b_1=13$.  This history now
ends where subtrajectory~2 starts.  This gives the match~$(2,1)$
even before we know the final value of $a_1$.

\begin{lemma}[Matching the subtrajectories]\label{lem:matching}
Let $L>0$ and $H=(1+k/2)L$.  Suppose that during a finite patrol
on $[0,H]$, $k$ robots visit every site in every closed window of
length $L$.

Then there are times
$$
  0\le a_i\le H-L,\qquad L\le b_i\le H
$$
and a perfect matching of the $k$ starts to the $k$ ends such that
every visit marked in the histories on $[0,b_i]$ lies on its robot's
subtrajectory.  Each match $(i,j)$ has one of the following forms.
\begin{enumerate}[label=(\roman*)]
\item \emph{Return.}  We have $i=j$ and $b_i-a_i=L/2$.
\item \emph{Revisit.}  Subtrajectory~$i$ lasts more than
$L/2$ and
\begin{equation}\label{eq:revisit}
  f_i(a_i)=f_j(b_j)\in P,\qquad 0<b_j-a_i\le L.
\end{equation}
\end{enumerate}
A revisit may also have $i=j$.
\end{lemma}

\subsection{A displaced match on a six-site cycle}
\label{sec:example}

\begin{figure}[htbp]
\centering
\includegraphics{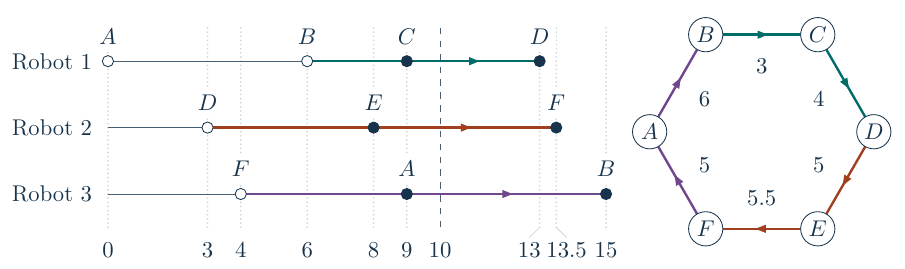}
\caption{On the left, the dashed line marks the initial end time
$10$.  The arrows show the retained subtrajectories, and filled dots
mark the latest recorded visits when the matching becomes perfect.
On the right, the same subtrajectories in traversal order form one
lap.  The numbers are edge lengths.}
\label{fig:record}
\end{figure}

How do we obtain the matching in Figure~\ref{fig:piece-match}?
The curves at the top are schematic.  For the same visit times
on a cycle of length $28.5$, place $A,B,C,D,E,F$ at clockwise
distances $0,6,9,13,18,23.5$ from $A$.  Three robots start at
distances $0,10,19.5$ and move clockwise at unit speed.
The gaps between consecutive robots are $10$, $9.5$, and $9$,
so the patrol meets deadline $L=10$ (Figure~\ref{fig:record}).

Initially all three histories end at time $10$.  Can we keep just
the last $L/2=5$ time units of each history and retrace them?
For robot~1 this works.  Its only marks are at $B,C$ at times $6,9$,
since robot~3 visited $A$ at time $9$ after robot~1 visited it
at time zero.  We keep $[5,10]$ and match start~1 to end~1.

For robot~2 the last five time units would miss its earliest mark,
at $D$ at time $3$.  We start subtrajectory~2 there and extend robot~1's
history to its visit to $D$ at time $13$.  The mark at $D$ moves
to robot~1.  Matching start~2 to end~1 displaces start~1.  We
discard the start time $5$ but keep robot~1's entire history.

When we reconsider robot~1, its last five time units now begin at
$13-5=8$, too late to keep its mark at $B$ at time $6$.
We start subtrajectory~1 at $B$ and extend robot~3's history to its visit
to $B$ at time $15$.  This matches start~1 to end~3.
Finally, we start subtrajectory~3 at its earliest mark, at $F$
at time~$4$.
We extend robot~2's history to its visit to $F$ at time $13.5$
and match start~3 to end~2.

The last column lists partners in start order.  A dash means no partner.
$$
  \begin{array}{cclcc}
  \text{Start }i & a_i & \text{Match} & (b_1,b_2,b_3)
  & \text{Partners}\\ \hline
  1 & 5 & \text{return} & (10,10,10) & (1,-,-)\\
  2 & 3 & \text{revisit at }D & (13,10,10) & (-,1,-)\\
  1 & 6 & \text{revisit at }B & (13,10,15) & (3,1,-)\\
  3 & 4 & \text{revisit at }F & (13,13.5,15) & (3,1,2)
  \end{array}
$$
We follow the three subtrajectories in order, from $B$ to $D$,
from $D$ to $F$ and from $F$ back to $B$.  Their time intervals
are $[6,13]$, $[3,13.5]$ and $[4,15]$.
Pairing visits by site instead of by robot
just permutes the end times, so the three gaps have the same sum
as the three durations,
$$
  7+10.5+11=(15-6)+(13-3)+(13.5-4)=28.5.
$$
Two subtrajectories last longer than $L$.  Spacing the three robots
equally on the closed walk reduces the latency from $10$ to
$28.5/3=9.5$.

\subsection{Constructing the matching}

\begin{proof}[Proof of Lemma~\ref{lem:matching}]
\notanchor{matching}%
Our goal is a perfect matching between the $k$ starts and the $k$
ends.  During the construction we maintain a partial matching $M$.
Initially $M$ is empty, all end times are $L$, and no start times
have been chosen.  A start or end is \emph{free} if it has no partner.
The start and end of the same robot can be free independently.

At each step we match a free start~$i$ to an end~$j$.  If end~$j$
is free, we add $(i,j)$ to $M$.  Otherwise we replace its current
edge $(r,j)$ by $(i,j)$, freeing start~$r$.

We choose $a_i$ when we match start~$i$ and keep it fixed while
that match survives.  If we remove $(i,j)$, we discard $a_i$.
We keep the entire history of robot~$i$ so that we can recompute
the marks and use them to choose a new $a_i$ when we match
start~$i$ again.

We maintain three properties.
\begin{enumerate}[label=(\arabic*)]
\item Every free end~$j$ still has $b_j=L$.
\item For every matched start~$i$, all marks on robot~$i$ lie in
$[a_i,b_i]$.
\item Every current match is a return or a revisit as in the
statement.  In particular, for $(i,j)\in M$,
\begin{equation}\label{eq:endgap}
  b_j\le a_i+L\le b_i+L/2.
\end{equation}
\end{enumerate}
These properties hold initially.  End times never decrease.

\paragraph{How much time is available?}
\notanchor{free}%
Suppose start~$i$ is free.  End~$i$ may already have a partner,
so robot~$i$'s history may extend beyond time~$L$.  To bound $b_i$, draw
one vertex per robot and an arc $r\to s$ for each match $(r,s)\in M$.
The arc points from the robot whose start we matched to the robot
whose end we used.  For a revisit, we traverse the pieces in the
opposite order, as in Figure~\ref{fig:piece-match}.
Each start and each end has at most one partner, so every vertex
has outdegree and indegree at most one.  The components are directed
paths and cycles, including isolated vertices and loops.

Vertex~$i$ has no outgoing arc, so its component is a directed path
ending at $i$, possibly of length zero.  The first vertex has no
incoming arc, so its end is free.  By property~(1), its history
ends at time~$L$.
Along each arc $r\to s$ we have $b_s\le b_r+L/2$
by~\eqref{eq:endgap}.  The path has at most $k-1$ arcs, so
\begin{equation}\label{eq:horizon}
  b_i\le L+(k-1)L/2=H-L/2.
\end{equation}
The last $L/2$ time units of robot~$i$'s history begin at
$b_i-L/2\le H-L$.  Any earlier mark therefore has time $p<H-L$,
so Lemma~\ref{lem:later} guarantees a later visit to the same site
in $(p,p+L]$.

\notanchor{updates}%
Before we choose a match, we fix a finite set of possible end times
for Case~2.  This will ensure termination even if a robot visits a
site infinitely often.  Since $H-L=kL/2$, we can cover $[L,H]$ by
$\lceil k/2\rceil$ consecutive closed intervals of length at most $L$.
For each site~$v$ and each interval in which the team visits $v$,
select the first and last visit times to $v$ in that interval.
These times exist because the set of visit times to $v$ is closed
and each interval is compact.  We still use all visits when
computing marks.

\paragraph{Choosing a match.}
If no start is free, we stop.  The $k$ starts then have $k$ distinct
partners, so $M$ is perfect.  Otherwise choose any free start~$i$.
The marks on robot~$i$ determine which of the two cases applies.

\emph{Case 1.  No mark precedes $b_i-L/2$.}
Set $a_i=b_i-L/2$ and match start~$i$ to its own end.  This
retains all marks, including any at the start time $a_i$.  The same
rule applies if robot~$i$ has no marks.  By~\eqref{eq:horizon},
$a_i\le H-L$.

\notanchor{case}%
\emph{Case 2.  Some mark precedes $b_i-L/2$.}
Let $p$ be the time of the earliest mark on robot~$i$ and $v$ the
corresponding site.  Set $a_i=p$.  Two facts about $p$ matter.
It is the earliest mark on this robot, so we retain all its marks.
It is also the latest recorded visit to $v$, so a later visit to
$v$ must lie outside the recorded histories.

By~\eqref{eq:horizon},
$$
  p<b_i-L/2\le H-L.
$$
By Lemma~\ref{lem:later}, some robot visits $v$ at a time
$t\in(p,p+L]$.  This visit is unrecorded, so $t>L$ since all
histories include $[0,L]$.  Let $[a,b]$ be one of our intervals
containing $t$.  If $a>p$, the first visit to $v$ in this interval
lies in $[a,t]\subseteq(p,p+L]$.  If $a\le p$, the last visit lies
in $[t,b]\subseteq(p,p+L]$ because $b\le a+L\le p+L$.

Let $q\in(p,p+L]$ be the selected time just found, and choose
any robot~$j$ visiting $v$ at time $q$.  If $q\le b_j$, this visit
would contradict the mark at $p$.  Thus $b_j<q\le p+L<H$.
Extend robot~$j$'s history to $q$, setting $b_j=q$, and match
start~$i$ to end~$j$.  This is a
revisit, since the endpoints coincide at $v$ and $q-p\le L$.
The duration $b_i-a_i$ was already greater than $L/2$ before
the extension.  It increases if $j=i$ and stays fixed otherwise.

\paragraph{Preserving the three properties.}
After either case, we recompute the marks.  Once an end has a
partner, it never becomes free again.  We can extend a robot's
history only when we choose its end.  Thus every free end still
has end time $L$.

Suppose a recorded visit to $v$ at time $t$ is unmarked.  Since we
mark all ties, $t<p_v$.  For each robot~$i$ we keep its entire
history from time zero to $b_i$, even when we remove a matching
edge.  The later visit at $p_v$ therefore stays recorded, even if
it loses its mark.  The visit at $t$ can never become marked.

Consider a start~$r$ whose match remains unchanged in this step.
Every visit by robot~$r$ before $a_r$ was unmarked and stays
unmarked.  If we extend robot~$r$'s history, every new visit
lies after its previous end time and hence after $a_r$.
Thus all marks on robot~$r$ still lie on its subtrajectory.

Now consider the start~$i$ that we matched in this step.  We chose
$a_i$ to retain all visits marked on robot~$i$ before the step.
Robot~$i$ can gain a mark only if we extend its own history.
This happens only in Case~2 when $j=i$.  Any new mark then lies
after the previous end time and hence on subtrajectory~$i$.

Finally, if the match $(r,s)$ remains unchanged in this step,
the start time $a_r$ and the end time $b_s$ stay fixed.
For a return, $r=s$, so the duration $b_r-a_r$ remains $L/2$.
For a revisit, the two visits in~\eqref{eq:revisit} stay fixed
even if robot~$r$'s history grows.  Since $b_r$ never decreases,
the duration $b_r-a_r$ remains greater than $L/2$.

\paragraph{Why the process ends.}
After Case~2 the visit to $v$ at time $q$ stays recorded even
if the match is displaced.  The next time we apply Case~2 at $v$,
the marked time is therefore at least $q$, so the new revisit
must be strictly later.  Thus we use each pair $(v,q)$ at most
once.  With at most two selected times per site per interval,
there are at most $2n\lceil k/2\rceil$ extensions.

Case~1 creates a return $(i,i)$.  It cannot displace another
return, since start~$i$ was free.  Thus each application of
Case~1 increases the number of returns by one, so at most $k$
can occur in a row.  The process therefore terminates.  Since
one of the two cases applies whenever a start is free, the final
matching is perfect.
\end{proof}

The bound on the number of extensions alone does not give a
polynomial-time algorithm for converting arbitrary trajectories
into a cyclic patrol.  For example, the time needed to find the
first and last visits to a site in an interval depends on how
the trajectories are given.  We assume no particular representation.

\subsection{Closing the walks}

\begin{proof}[Proof of Proposition~\ref{prop:latest}]
\notanchor{permutation}\label{proof:latest}%
Apply Lemma~\ref{lem:matching}.  Write $\pi(i)=j$ when start~$i$
is matched to end~$j$.  A return $(i,i)$ forms a cycle by itself.
Follow its subtrajectory and retrace it.  The resulting walk takes
$2(b_i-a_i)=L$ time units.

Every other cycle~$C$ of $\pi$ consists of revisits.  After
subtrajectory~$j$ follow subtrajectory~$\pi^{-1}(j)$, preserving
the original durations.  The endpoints coincide by~\eqref{eq:revisit}.
The arrows in Figure~\ref{fig:piece-match} follow the order of
traversal.  For example, $\pi(2)=1$, so at $D$ we follow
subtrajectory~1 by subtrajectory~2.
For a revisit with $i=j$, subtrajectory~$i$ is already closed.

Subtrajectory~$i$ lasts $b_i-a_i$ time units.  Its start, however, is
matched to end~$\pi(i)$.  By~\eqref{eq:revisit}, the two visits
to the same site are at most $L$ time units apart.  The subtrajectory can
last longer than $L$ because its own end~$b_i$ may come later
than $b_{\pi(i)}$.  In Section~\ref{sec:example}, for instance,
subtrajectory~2 lasts $13.5-3=10.5$ time units, but the two visits to $D$
are only $13-3=10$ time units apart.

In Figure~\ref{fig:piece-match}, the gap at $D$ shifts
subtrajectory~2 by $10$.  The gap at $F$ increases the shift to
$10+9.5=19.5$ for subtrajectory~3.  Adding the closing gap of $9$
at $B$ gives the lap time $28.5$.

We traverse each subtrajectory of $C$ exactly once.  Since $\pi$ permutes
$C$, replacing $b_i$ by $b_{\pi(i)}$ in the sum uses each end
time exactly once and leaves every start time in place.  Thus
the total duration equals the sum of $|C|$ gaps, each at most $L$,
\begin{equation}\label{eq:duration}
  \sum_{i\in C}(b_i-a_i)
  =\sum_{i\in C}(b_{\pi(i)}-a_i)\le |C|L.
\end{equation}
The speed bound~\eqref{eq:speed} ensures that each
walk's length is at most its duration.

\notanchor{groups}%
Several closed walks may visit the same site.  An assignment requires
disjoint groups of sites, so we assign each site to exactly one walk
that visits it.

Consider the histories of all robots when the matching becomes
perfect.  For each site~$v$, choose one of the visits to~$v$ marked
at that point.  Suppose robot~$i$ made the chosen visit.
Lemma~\ref{lem:matching} ensures that the visit lies on
subtrajectory~$i$.  Let $C$ be the cycle of $\pi$ containing~$i$.
The closed walk for cycle~$C$ traverses subtrajectory~$i$ and hence
visits~$v$.  Assign~$v$ to this walk.

Let $S_C$ be the set of sites assigned to the walk for cycle~$C$.
The nonempty sets $S_C$ thus partition $P$.  For each such group,
Section~\ref{sec:model} shows that a shortest tour of $S_C$ is no
longer than the closed walk that visits all its sites.  Hence
$\tsp(S_C)\le |C|L$, also for a return.  Give each group $S_C$
the $|C|$ robots of its cycle.  Distribute any robots from cycles
without assigned sites among the nonempty groups.  This cannot
increase any tour length per robot, so the assignment has value at
most $L$.
\end{proof}

\begin{proof}[Proof of Theorem~\ref{thm:main}]
\leavevmode\phantomsection\label{proof:main}%
Fix $L>\OPT_k(P)$.  By the definition of the infimum there is a
patrol of latency at most $L$.  By Lemma~\ref{lem:windows}, it visits
every site in every closed window of length $L$ during its first
$(1+k/2)L$ time units.  Proposition~\ref{prop:latest} in
Section~\ref{sec:idea} constructs from these visits an assignment
of value at most $L$.  Hence $\CYC_k(P)\le L$ for every
$L>\OPT_k(P)$, which gives $\CYC_k(P)\le\OPT_k(P)$.
Equation~\eqref{eq:easy} gives the reverse inequality.  A minimizing
assignment in the finite minimum~\eqref{eq:cyc} attains this value.
\end{proof}

This argument includes $\OPT_k(P)=0$, since we used only $L>0$.
In a metric, the cyclic value is zero exactly when $k\ge n$.
In that case each site can have its own stationary robot.

\section{A sharp bound on the horizon length}
\label{sec:horizon}

We can now determine exactly how long a finite patrol must meet a
deadline to guarantee that some infinite patrol can meet it too.

\begin{theorem}[Finite horizon]
\label{thm:horizon}
Let $L>0$ and $H=(1+k/2)L$.
The following assertions are equivalent.
\begin{enumerate}[label=(\roman*)]
\item There is a finite patrol with $k$ robots on $[0,H]$ that meets
deadline $L$.
\item There is an infinite cyclic patrol with $k$ robots and latency at
most $L$.
\end{enumerate}
For every $0\le T<H$, replacing $H$ by $T$ makes the implication from
\textup{(i)} to \textup{(ii)} false on some set of $k+1$ sites on a line.
\end{theorem}

The robots may start the new patrol from different positions.
For example, the finite patrol could end with the team far from
a site that now needs a visit.

\begin{proof}
Proposition~\ref{prop:latest} gives an assignment of value at most
$L$ from (i).  Equal spacing on its tours gives (ii).  Conversely,
restrict a patrol as in (ii) to $[0,H]$ and apply
Lemma~\ref{lem:windows}.

\notanchor{sharp}%
To see why no shorter horizon suffices, scale distances and times
so that $L=1$.
Choose $1/2<s<1$ and let
$$
  v_i=is\quad (0\le i\le k),\qquad T_s=1+k(1-s).
$$
Robot~$i$, for $1\le i\le k$, waits at $v_i$ until time $t_i=i(1-s)$,
moves left at unit speed to $v_{i-1}$, and stays there up to $T_s$.
The edges between consecutive sites form an isometric copy of the line
segment in the metric graph.
The last arrival is at $t_k+s<T_s$.

\begin{figure}[htbp]
\centering
\includegraphics{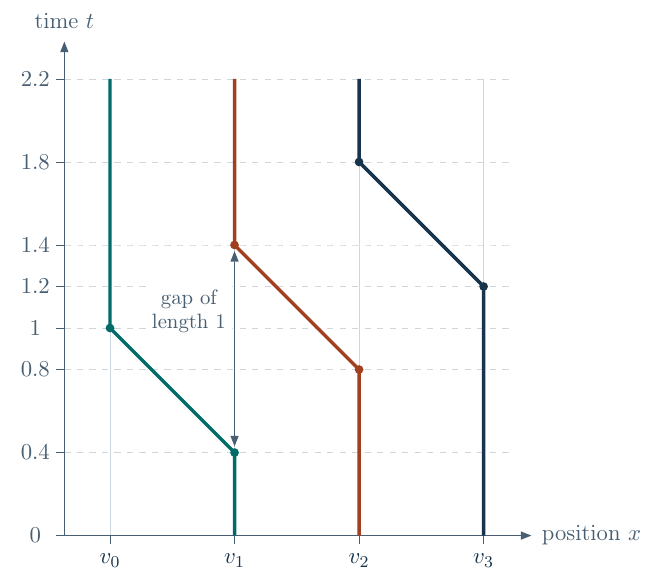}
\caption{Three robots and four sites spaced $s=0.6$ apart.
Read each trajectory upward.  Vertical segments show waits, and
each diagonal shows a trip to the left at unit speed.
The patrol lasts $2.2$ time units.  At $v_1$ the arrow marks
the gap from the departure at time $0.4$ to the arrival at time $1.4$.}
\label{fig:sharp}
\end{figure}

The first robot reaches $v_0$ at $t_1+s=1$ and stays there, so the initial
wait is one.
The last robot occupies $v_k$ until $t_k=T_s-1$, leaving a final gap of
one.
At each interior site~$v_i$, robot~$i$ waits until $t_i$ and robot $i+1$
arrives at $t_{i+1}+s$ and stays.
The only gap at $v_i$ has length
$$
  t_{i+1}+s-t_i=1.
$$
Every gap has length one and has a visit at one or both endpoints.
Thus every closed unit window in $[0,T_s]$ contains a visit to every site.
In Figure~\ref{fig:sharp}, the gap at $v_1$ lies between the
vertical segments for robots 1 and 2.

In any assignment of $k$ robots to $k+1$ sites, some group with
$r$ robots contains at least $r+1$ sites.  Its extreme sites are
at least $rs$ apart.  A tour must travel between them in both
directions, so its length is at least $2rs>r$.  Hence
$\CYC_k(P)>1$.  By Theorem~\ref{thm:main}, no infinite patrol
has latency at most one.

As $s$ decreases to $1/2$, $T_s$ approaches $1+k/2$ from below.
Given any shorter horizon $T$, choose $s$ so that $T_s\ge T$ and restrict
the patrol to $[0,T]$.
Rescaling proves the claim for every $L>0$.
\end{proof}

Allowing a small increase in latency lets us check finitely many
windows over the same horizon as in Theorem~\ref{thm:horizon}.

\begin{proposition}[Checking finitely many windows]
\label{prop:grid}
Let $L>0$, $\eps>0$, and $H=(1+k/2)L$.  There is a set of
$1+\lceil k/\eps\rceil$ closed windows of length $L$ in $[0,H]$
with the following property.  If $k$ robots visit every site in
each of these windows, then an infinite cyclic patrol with $k$
robots can achieve latency at most $(1+\eps)L$.
\end{proposition}

\begin{proof}
\notanchor{grid}%
Set $h=\eps L/2$.  The factor $1/2$ accounts for retracing, which
doubles the extra time allowed for a return.  Check the windows
starting at multiples of $h$ in $[0,H-L)$ and at $H-L$.  There are
$1+\lceil k/\eps\rceil$ such windows.  For each site, select one
visit in each window.

We modify the construction of Lemma~\ref{lem:matching} in three ways.

\begin{enumerate}
\item We use only the selected visits, both for extending histories
and for computing marks.
\item A return may retain up to $L/2+h$ time units before retracing.
\item The two visits of a revisit may be up to $L+h$ time units apart.
\end{enumerate}

We keep the original bound $b_j-b_i\le L/2$ for every match $(i,j)$.
This allows us to use the same horizon as before.  Free ends still
stay at $L$, so the path argument for~\eqref{eq:horizon} gives
$b_i\le H-L/2$ for every free start~$i$.

For each site, mark its latest selected visit in the current
histories, including all ties.  The first window supplies a visit
to every site.

Choose a free start~$i$.  If no mark on robot~$i$ precedes
$b_i-L/2-h$, make a return with $a_i=\max\{0,b_i-L/2-h\}$.
Otherwise set $a_i$ to the earliest marked time $p$ on robot~$i$.
Since $p<H-L-h$, the first checked window starting strictly after
$p$ begins no later than $p+h$.  The selected
visit to the same site in that window, say by robot~$j$ at time $q$,
satisfies
$$
  p<q\le p+L+h<b_i+L/2\le H.
$$
If $q\le b_j$, this later selected visit would already be recorded,
contradicting the mark at $p$.  Extend history~$j$ to $q$ and match
start~$i$ to end~$j$.  This preserves the bound on $b_j-b_i$,
even if $i=j$.  For surviving matches the difference cannot increase.

The same argument as in Lemma~\ref{lem:matching} retains all marks.
Each revisit adds a previously unrecorded selected visit, so only
finitely many revisits occur.  A return cannot displace another
return, so at most $k$ returns occur in a row.  Thus the process
terminates with a perfect matching.

Close the walks as in Proposition~\ref{prop:latest}.  A return takes
at most $2(L/2+h)=L+2h$ including retracing.  Each revisit gap is
at most $L+h$, so a cycle~$C$ of revisits takes at most $|C|(L+h)$
by~\eqref{eq:duration}.  Thus the cyclic patrol achieves latency at
most $L+2h=(1+\eps)L$.
\end{proof}

\section{Algorithmic consequences}
\label{sec:algo}

What is the least latency we can achieve with $k$ robots?  By
Theorem~\ref{thm:main}, we can answer this question by choosing the
groups of sites and their team sizes.  If $k\ge n$, we can achieve
zero latency by stationing at least one robot at each site.
For $k<n$, a direct dynamic program takes $O^*(3^n)$ time for
rational distances.  To bring the running
time down to $O^*(2^n)$, we first ask a simpler question.  Can $k$
robots meet a given deadline?  Section~\ref{sec:fast} answers this
question by subset convolution.

We can speed up the search further if we allow a small increase in
latency.  For $0<\delta\le1$, Section~\ref{sec:blocks} collects the
$n$ sites into at most $\lceil 2k/\delta\rceil$ blocks.  Keeping each
block together costs at most a factor of $1+\delta$ in latency.

We report a patrol by its tour orders and team sizes in binary.
In operation counts we assume that a subset index fits in one word
and that arithmetic and exact comparisons of tour lengths take unit
time.  For rational inputs we account separately for bit complexity.

\subsection{Feasibility certificates}
\label{sec:certificates}

\notanchor{demand}%
Fix a deadline $L>0$.  A team of $m$ robots equally spaced on a
shortest tour of a nonempty group $S$ guarantees latency at most
$L$ if $\tsp(S)\le mL$.  The least such team size is the
\emph{robot demand} of $S$,
$$
  r_L(S)=\max\{1,\lceil\tsp(S)/L\rceil\}.
$$
Even a singleton needs one robot.  By Theorem~\ref{thm:main},
the deadline is feasible exactly when some partition $\mathcal{S}$
of $P$ satisfies
$$
  \sum_{S\in\mathcal{S}}r_L(S)\le k.
$$
Any spare robots can join existing teams.

The demand agrees with the count of
Zhao et~al.~\citep[equation~(4)]{ZhaoSKZHS2026} for a shortest tour
at unit speed and with the component count of
Chen et~al.~\citep[Section~2]{ChenHHY2026} for a connected group
in a tree with every vertex monitored.

\begin{proposition}\label{prop:np}
For a nonnegative rational deadline, feasibility is in NP with a
rational distance matrix, even if $k$ is given in binary.  It is
decidable with rational Euclidean coordinates.
\end{proposition}

\begin{proof}
The zero deadline is feasible exactly when $k\ge n$.
For $L>0$, a certificate lists a partition, a cyclic order for each
group, and positive team sizes summing to~$k$.  For a group with
$m$ robots, the verifier checks that the listed tour has length at
most $mL$.  Equal spacing on these tours yields a feasible patrol.
Conversely, Theorem~\ref{thm:main} supplies such a certificate whenever
a feasible patrol exists.  There are at most $n$ teams, and each
team size takes $O(\log(k+1))$ bits.  With rational distances, the
verifier can check the partition, the team sizes and the tour lengths
in polynomial time.  It need never prove that a tour is shortest.

With rational Euclidean coordinates, enumerate the certificates and
compare each sum of square roots with $mL$ using exact real algebraic
arithmetic.  The finite enumeration gives a decision procedure.
\end{proof}

Afshani et~al.~\citep[Appendix~B of the full version]{AfshaniBBGLNRSWY2022}
discretize the problem for integer distances and deadlines.  They
subdivide each edge between sites into unit edges and show that
rounding departure times down to integers preserves feasibility.
In each time step a robot then waits at a site or traverses one unit
edge.  For a positive integer deadline $L$, record at each integer
time the position of each robot and the time since the last visit
to each site.  For a site still awaiting its first visit, count from
time zero.  Discard states in which an unoccupied site has waited
$L$ time units.
The remaining state space is finite, and a feasible infinite patrol
exists exactly when a cycle is reachable from an initial state.
Scaling extends this test to rational distances and deadlines.

\subsection{Hardness}
\label{sec:hardness}

For one robot with equal priorities, the problem is equivalent to
metric TSP~\citep[Section~1]{AfshaniBBGLNRSWY2022}.  Alamdari, Fata
and Smith~\citep[Theorem~2.3]{AlamdariFS2014} used this equivalence
to prove APX-hardness.  Chen, Hung and
Klasing~\citep[Section~5]{ChenHK2024} noted the $123/122$
inapproximability bound for one robot.

\begin{proposition}
Fix $k\ge1$.  With a rational distance matrix and nonnegative rational
deadline, feasibility is strongly NP-complete.  Minimizing the value
of a patrol solution is APX-hard, and for each constant
$1\le\alpha<123/122$ it is NP-hard to find a solution of value at most
$\alpha\OPT_k(P)$.  With rational Euclidean coordinates and a
nonnegative rational deadline, feasibility is NP-hard even in the
plane.
\end{proposition}

\begin{proof}
In all three reductions we add $k-1$ sites.  Fix a deadline $L$.
If each added site is farther than $kL/2$ from every other site, a
tour containing an added site and another site has length greater
than $kL$.  Indeed, both tour edges incident to the added site are
longer than $kL/2$.  Such a tour exceeds the deadline even with all
$k$ robots.

Thus in any solution of value at most $L$, each added site forms a
singleton group and exactly one robot serves all the original sites.
Conversely, an original tour of length at most $L$ extends to a
solution by assigning one robot to each added site.

\emph{Metric TSP reduction.}
\notanchor{upper}%
Take a rational symmetric metric TSP instance on $n\ge3$ sites and
let $U$ be the length of an arbitrary initial tour.  Set every
distance between distinct sites with at least one added endpoint
to $(k+1)U$.  Every original distance is at most $U$ by the triangle
inequality along the initial tour, so each triangle involving an
added site has two equal longest sides.  This gives a metric.
The sum of $n$ rational distances and its multiple $(k+1)U$ have
polynomial bit length.

Every tour of the original sites extends at the same value.  From
a patrol solution of value $z\le U$, the separation argument at
deadline~$U$ gives a tour of length at most $z$ on the original
sites.  If $z>U$, return the initial tour.  The optima therefore
agree, and we recover a TSP tour with at most the approximation
ratio of the given solution.

The MAX SNP-hardness of TSP with distances one and
two~\citep{PapadimitriouY1993} gives APX-hardness under reductions
that preserve polynomial-time approximation
schemes~\citep{KhannaMSV1998}.  The $123/122$
bound follows from the inapproximability of symmetric metric
TSP~\citep[Theorem~4]{KarpinskiLS2015}.

\emph{Strong NP-completeness.}
Given an undirected Hamiltonian cycle instance~\citep{Karp1972}
on $n\ge3$ vertices, give adjacent vertices distance one and other
distinct vertices distance two.  A tour has length at most $n$
exactly when it is a Hamiltonian cycle.  Use the metric reduction
and test deadline~$n$.  The optima agree, and $U\le 2n$ keeps the
distances and deadline polynomially bounded integers.
Proposition~\ref{prop:np} gives membership in NP.

\emph{Planar Euclidean hardness.}
Take the $n\ge3$ integer points of a grid graph.  A tour has length
at most $n$ exactly when every step has length one, so testing
for such a tour is the Hamiltonian cycle problem on grid
graphs~\citep[Theorem~2.1]{ItaiPS1982}.  Let $x_{\max}$ be the
largest original horizontal coordinate and add the points
$(x_{\max}+i(k+1)n,0)$ for $1\le i<k$.  Their coordinates have
polynomial bit length.  The separation argument at deadline~$n$
gives the equivalence.
\end{proof}

\subsection{Exact computation by dynamic programming}
\label{sec:exact}

\notanchor{blocks}%
Suppose some sites must stay together in the same group.  Collect
them into \emph{blocks} and allow each group to be any union of
whole blocks.  For the exact algorithm each site forms its own
block.  In Section~\ref{sec:blocks} we use larger blocks to speed
up the search at a small cost in latency.

Let $B_1,\ldots,B_q$ partition $P$ into nonempty blocks.  For each
nonempty $A\subseteq[q]$, suppose we have a tour of
$P_A=\bigcup_{a\in A}B_a$ of length $\ell(A)$.  The same dynamic
program works with shortest tours and with approximate tours.

\notanchor{blockvalue}%
For $U\subseteq[q]$ and $0\le r\le k$, let $D(U,r)$ be the least
possible maximum tour length per robot when we partition $U$ and
allocate exactly $r$ robots to the given tours of its parts.
Set $D(\varnothing,0)=0$, $D(U,0)=+\infty$ for $U\ne\varnothing$,
and $D(\varnothing,r)=+\infty$ for $r>0$.

Suppose $U\ne\varnothing$ and $r>0$.  Every partition has exactly
one part $A$ containing the least index in $U$.  If we give that
part $j$ robots, its tour contributes $\ell(A)/j$ and we have
$r-j$ robots left for $U\setminus A$.  Conversely, any solution
for the remaining blocks extends to one for $U$ by adding this
team.  Thus
\begin{equation}\label{eq:dp}
  D(U,r)=
  \min_{\substack{A\subseteq U,\ \min U\in A\\1\le j\le r}}
  \max\left\{\frac{\ell(A)}{j},D(U\setminus A,r-j)\right\}.
\end{equation}
Each index is outside $U$, in $U\setminus A$, or in $A$.
Thus there are at most $3^q$ pairs $(U,A)$.
Trying at most $k^2$ choices of $r$ and $j$ per pair takes
$O(k^2 3^q)$ operations.  Storing a minimizing choice per state takes
$O(k2^q)$ space in addition to the tours.

\notanchor{heldkarp}%
With singleton blocks and shortest tours, $D([n],k)=\OPT_k(P)$
by Theorem~\ref{thm:main}.  To compute the tours, identify each
singleton block with its site and use the Held--Karp
recurrence~\citep{HeldK1962}.  For nonempty $A$ and $v\in A$, let
$F(A,v)$ be the length of a shortest Hamiltonian path on $A$ from
its least site $a$ to $v$.

Set $F(\{a\},a)=0$ and $F(A,a)=+\infty$ for $\lvert A\rvert>1$.
For $v\in A\setminus\{a\}$,
$$
  F(A,v)=\min_{w\in A\setminus\{v\}}
  \{F(A\setminus\{v\},w)+d(w,v)\}.
$$
Removing the last site $v$ preserves the start~$a$.  Closing the
path back to $a$ gives
$$
  \tsp(A)=\min_{v\in A}\{F(A,v)+d(v,a)\}.
$$
Storing the minimizing predecessors recovers the tour orders.
Including~\eqref{eq:dp}, the exact algorithm uses
$O(n^2 2^n+k^2 3^n)$ operations and stores $O((n+k)2^n)$ numbers
and indices.

\subsection{Faster partitioning by subset convolution}\label{sec:fast}

Fix one supplied tour of length $\ell(A)$ for each nonempty set of
blocks $A$.  For an assignment with groups $P_A$ and team sizes $m_A$,
the assignment value in Section~\ref{sec:finite} is
$\max_A\tsp(P_A)/m_A$, where the maximum is over its groups.
Using the supplied tours gives a solution of value
$\max_A\ell(A)/m_A$.  This value is at least the assignment value,
and the two agree if all selected tours are shortest.
The recurrence~\eqref{eq:dp} minimizes the solution value on the
supplied tours by choosing the partition and team sizes.

Fix a deadline $L\ge0$.  For each group $P_A$, we charge the
smallest team size $j\in[k]$ for which the supplied tour satisfies
$\ell(A)\le jL$.  If no such $j$ exists, we charge $k+1$.  This cap
suffices because a single group with that cost already exceeds the
robot budget.

Our algorithm proceeds in four steps.

\begin{enumerate}
\item \textbf{Deadline test.}  Determine whether some partition
has total cost at most $k$.
\item \textbf{Repeated squaring.}  Use fast subset convolution to
minimize the sum of the capped group costs over all partitions.
\item \textbf{Binary search.}  Find the least feasible deadline
among the quotients $\ell(A)/j$.
\item \textbf{Reconstruction.}  Recover a partition and team sizes
attaining this deadline.
\end{enumerate}

The deadline test is an instance of weighted set partitioning.
We use fast subset convolution, introduced by
Bj\"orklund et~al.~\citep{BjorklundHKK2007}.

\begin{proposition}\label{prop:fast}
Given the supplied tour lengths $\ell(A)$ for all nonempty sets of
blocks, we can compute the minimum solution value $D([q],k)$ and
recover a partition and team sizes attaining it on those tours in
$2^q\operatorname{poly}(q,k)$ operations.  For a rational distance
matrix we can compute an optimal patrol in $O^*(2^n)$ time, where
\notanchor{ostar}%
$O^*$ suppresses factors polynomial in the input size.
\end{proposition}

\begin{proof}
\notanchor{capped}%
Fix a deadline $L\ge0$.  For a nonempty set of blocks $A$, we
seek the least team size $j$ for which the given tour of $P_A$
has length at most $jL$.  If even $k$ robots fall short, charge
$k+1$.  Thus the cost of a group is
$$
  c_L(A)=\min\bigl(\{k+1\}\cup\{\,j\in[k]\mid \ell(A)\le jL\,\}\bigr).
$$
Set $c_L(\varnothing)=0$.  Comparisons with $jL$ suffice to compute
the costs, even for $L=0$.

\notanchor{iteration}%
For $i\ge1$ and $U\subseteq[q]$, let $H_i(U)$ be the minimum sum of
group costs over partitions of $U$ into at most $i$ groups.  The
empty partition costs zero.  Since every partition has at most
$q$ groups, we have
$$
  D([q],k)\le L\quad\Longleftrightarrow\quad H_q([q])\le k.
$$
Indeed, to attain solution value at most $L$ on the supplied tours,
each chosen group $A$ needs at least $c_L(A)$ robots.  If the costs
sum to at most $k$, we can give each group $A$ its $c_L(A)$ robots
and distribute any spare robots among the groups.

\notanchor{convolution}%
We compute $H_q$ by repeated squaring.  For functions $g$ and $h$
on subsets of $[q]$, define their min-sum subset convolution by
$$
  (g*h)(U)=\min_{A\subseteq U}\{g(A)+h(U\setminus A)\}.
$$
Given a partition of $U$ into at most $2i$ groups, divide the
groups into two families of at most $i$ groups each.  Their unions
are complementary subsets of $U$.  Either family may be empty.
Conversely, partitioning each of two complementary subsets into
at most $i$ groups gives at most $2i$ groups in total.  Hence
$$
  H_1=c_L,\qquad H_{2i}=H_i*H_i.
$$

Every nonempty $U$ can form a single group, so
$0\le H_i(U)\le c_L(U)\le k+1$.  A partition with more than $k$
groups costs at least $k+1$ and can never improve on a single group.
Thus $H_i=H_q$ as soon as $i\ge\min\{q,k\}$.  We need only
$\lceil\log_2\min\{q,k\}\rceil$ squarings.  All entries are integers
between zero and $k+1$, so the min-sum bound of
Bj\"orklund et~al.~\citep[Theorem~3]{BjorklundHKK2007} gives
$2^q\operatorname{poly}(q,k)$ time per deadline test.

The maximum ratio in a minimizing solution is attained by one of its
groups.  Thus $D([q],k)$ is one of the at most $k(2^q-1)$
quotients $\ell(A)/j$ with $A\ne\varnothing$ and $1\le j\le k$.
Sort them and binary search for the least feasible deadline.
Feasibility is monotone in $L$, so $O(q+\log k)$ tests suffice.

To recover the partition we need only $c_L$ and the final table
$H_q$ at this deadline.  Start with $U=[q]$.  While $U$ is nonempty,
find a set $A\subseteq U$ containing $\min U$ such that
$$
  c_L(A)+H_q(U\setminus A)=H_q(U).
$$
Such a group exists.  Let $A$ be the group containing $\min U$ in
a minimum-cost partition of $U$.  The remaining groups must have
minimum cost on $U\setminus A$, since otherwise we could improve
the partition of $U$.  Give $A$ its $c_L(A)$ robots and continue
with $U\setminus A$.  The costs sum to $H_q([q])\le k$.  Distribute
any spare robots.  With $s$ indices left, there are $2^{s-1}$
candidates for $A$.  Each step removes at least one index, so we
examine at most $\sum_{s=1}^q 2^{s-1}=2^q-1$ candidates in total.

For a rational distance matrix, use a stationary assignment if
$k\ge n$.  Otherwise $k<n$, so the factors polynomial in $k$ are
polynomial in the input size.  Use singleton blocks and compute
shortest tours by the Held--Karp recurrence, keeping predecessors.
Each tour length is a sum of at most $n$ input distances, so the
lengths and the candidate quotients have polynomial bit length.
This gives $O^*(2^n)$ time.  The resulting patrol is optimal by
Theorem~\ref{thm:main}.
\end{proof}

Bj\"orklund, Husfeldt and Koivisto~\citep[Section~3.4]{BjorklundHK2009}
gave an inclusion--exclusion algorithm for maximizing the sum of
bounded integer weights in set partitioning.  We could apply it by
negating our costs and trying each possible number of groups.
Bj\"orklund, Husfeldt, Kaski and Koivisto~\citep{BjorklundHKK2007}
applied fast subset convolution to the Steiner tree problem with
polynomially bounded positive integer edge weights.
Van Rooij, Bodlaender and Rossmanith~\citep{RooijBR2009} generalized
the technique for dynamic programming on tree decompositions.
Other applications include computing rank-width~\citep{Oum2009},
finding minimum dominating sets~\citep{ChenRRS2018}, packing
edge-disjoint paths~\citep{DreierFHKRTW2019}, and scheduling unit
jobs with precedence constraints to minimize the
makespan~\citep{NederlofSW2025}.

\begin{figure}[!htbp]
\centering
\includegraphics[width=\linewidth]{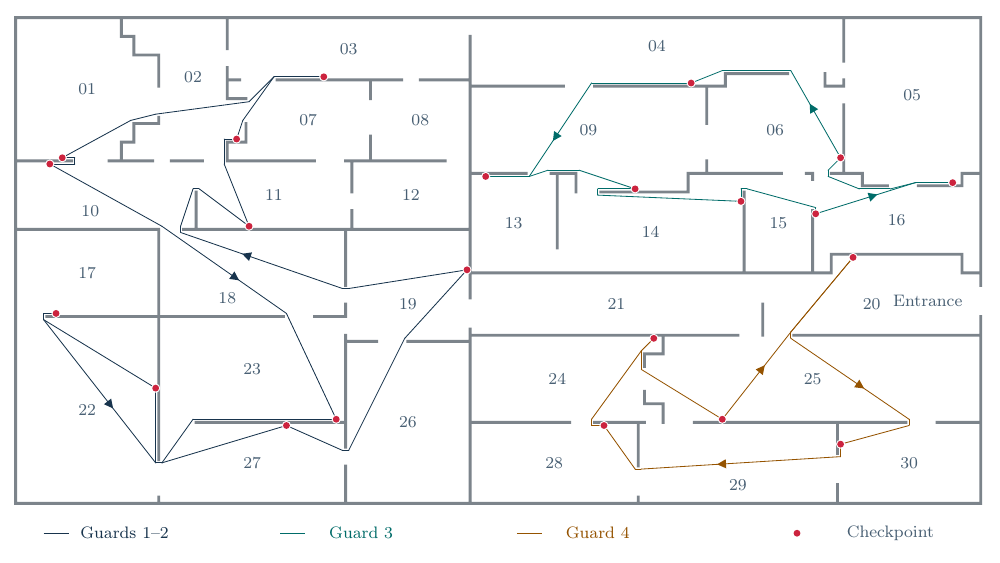}
\caption{An optimal four-guard patrol in the rounded walking-distance
metric of a 30-room museum.  Red dots mark the 22 checkpoints.
Guards~1 and~2 walk half a lap apart on the blue circuit.
Guards~3 and~4 each follow a shorter circuit alone.
The numbers identify rooms.}
\label{fig:museum}
\end{figure}

\paragraph{Museum instance.}
Why do two guards share the longest circuit in Figure~\ref{fig:museum}?
We computed shortest walking distances between checkpoints, multiplied
them by $10^6$ and rounded up.  This preserves the triangle inequality.
In the original units, the optimal latency for the rounded metric
is $193.733754$.  Below we give lengths and times to three decimal
places.

We compared the optimum with two ways of clustering the checkpoints.
For each method, we tried three and four clusters with a fixed budget
of four guards.  For each cluster count we ran
Euclidean $k$-means on the coordinates from 16 random starts.
For $k$-medoids we used walking distances.  We tried each checkpoint
as the first medoid and chose the remaining initial medoids in
farthest-first order.
For each partition we computed a shortest tour of every cluster and
tried all allocations of the four guards.  The best latencies were
$336.434$ for $k$-means and $205.020$ for $k$-medoids, respectively
$73.66\%$ and $5.83\%$ above the optimum.

The best $k$-medoids partition has four groups.  Two give exactly
the circuits of guards~3 and~4, of lengths $190.710$ and $169.656$.
The other two split the blue circuit into two groups of five
checkpoints each.  The tour through rooms 17, 19, 22, 23 and~27
has length $205.020$, and the tour through rooms 1, 2, 3, 10 and~11
has length $123.309$.

Take a deadline of $194$, just above the optimum.  The four groups
need $1+1+2+1=5$ guards.
Combining the last two groups gives a tour of length $387.468$.
This adds $59.139$ to the sum of the tour lengths, yet two guards
spaced half a lap apart visit each checkpoint on the combined tour
every $193.734$ time units.  The demand drops to $1+1+2=4$ guards.

For the museum instance, both exact implementations compute shortest
tours of all subsets with Held--Karp.
The direct implementation evaluates~\eqref{eq:dp}.
The $O^*(2^n)$ implementation tests deadlines by inclusion--exclusion
using the covering product of
Bj\"orklund et~al.~\citep[Section~2.5]{BjorklundHKK2007}.
This product allows the groups to overlap.  Given a cover, assign
each checkpoint to one tour that visits it and discard empty tours.
Shortcutting each remaining tour to its assigned checkpoints can
only decrease its length or leave it unchanged.  A shortest tour
of those checkpoints is therefore within the same robot budget.
For the supplied tours in Proposition~\ref{prop:fast}, the given
tour of a smaller set could be longer.  The subset convolution in
that proof enforces disjointness directly.

On one core of an Intel Core i5-10600 processor (3.30\,GHz), the median
wall-clock times over three runs were $9.20$\,s with the covering
product and $26.04$\,s with the direct recurrence.  We compiled both
with GCC 16.2.1 and \texttt{-O3}.  The timings start from the distance
matrix and include Held--Karp and patrol recovery.

\subsection{Constructing the blocks}
\label{sec:blocks}

The exponential factor in Proposition~\ref{prop:fast} depends on
the number of blocks.  How few blocks can we use if we allow a
factor of $1+\delta$ in latency?  Following the approach of Afshani
et~al.~\citep[Lemmas~6--8]{AfshaniBBGLNRSWY2022}, we first show
when we can keep a block intact.  We then use a bound on the number
of widely separated sites to construct the blocks.

\notanchor{optstar}%
Assume $k<n$ and let $L^*=\OPT_k(P)>0$.  Fix $0<\delta\le1$.
A team of $r$ robots can cover a tour of length $rL^*$ at the
optimal deadline.  Increasing the deadline to $(1+\delta)L^*$
allows an extra $\delta L^*$ of tour length per robot.  To join
two tours we can cross an edge between them and return along the
same edge.  One robot's share of the extra length pays for both
crossings if the edge has length at most
\notanchor{radius}%
$\rho=\delta L^*/2$.  We use $\rho$ only in the analysis.

\begin{lemma}[Merging groups]
\label{lem:merge}
Suppose each block is connected by edges of length at most $\rho$
with both endpoints in the block.
Then there is an assignment of value at most $(1+\delta)L^*$ whose groups
are unions of whole blocks.
\end{lemma}

\begin{proof}
Take an optimal assignment.  Form a graph on its groups, joining two
groups if an edge of length at most $\rho$ within a block connects
them.  Keep one such link between the two groups for each graph edge.
Because each block is connected by short edges, all groups meeting
the block belong to one connected component.  Merging the groups in
each component therefore gives a partition into unions of blocks.

Consider one component with $s$ groups and $r$ robots.
Their shortest tours have total length at most $rL^*$.  Root a
spanning tree of the component and start with the root group's tour.
Insert each child group's tour as a detour from its parent's tour.
Cross the link to the child, traverse its tour, and cross back.
This gives a closed walk through all sites in the merged group.
Shortcutting yields a tour of length at most
$$
  rL^*+2(s-1)\rho\le (1+\delta)rL^*,
$$
since each of the $s$ groups has at least one robot.
Assign the same $r$ robots to the merged group.
\end{proof}

The following packing bound limits the number of farthest-first
centers needed to ensure that every site lies within distance
$\rho$ of a center.

\begin{lemma}[Packing bound]
\label{lem:blockpacking}
If the distinct sites of a set $Q\subseteq P$ have pairwise distances
greater than $\rho$, then $\lvert Q\rvert<2k/\delta$.
\end{lemma}

\begin{proof}
Take an optimal assignment.  Consider one group with $r$ robots
and $m$ sites in $Q$.  If $m\ge2$, shortcut its tour to those $m$ sites.
The resulting tour has $m$ steps of length greater than $\rho$,
counting both directions when $m=2$.  Its length is at most $rL^*$,
so $m\rho<rL^*$ and hence $m<2r/\delta$.
The latter inequality holds for $m=0,1$ because $r\ge1$ and
$\delta\le1$.  Summing over the groups gives $\lvert Q\rvert<2k/\delta$,
since the groups partition $P$ and use $k$ robots in total.
\end{proof}

\begin{lemma}[Farthest-first blocks]
\label{lem:blocks}
We can use $O(nq)$ distance queries and elementary operations to form
$$
  q=\min\{n,\lceil 2k/\delta\rceil\}
$$
blocks satisfying Lemma~\ref{lem:merge}.
\end{lemma}

\begin{proof}
Choose one site as the first center.
\notanchor{centers}%
For a nonempty center set $C$,
let $d(v,C)=\min_{c\in C}d(v,c)$ be the distance from site~$v$ to
its nearest center.  Repeatedly add a site maximizing $d(v,C)$
until there are $q$ centers~\citep{Gonzalez1985}.  Assign each site
to a nearest center, breaking ties consistently.  Each center
belongs to its own block.  After adding a center, one comparison
per site updates its nearest center, using $O(n)$ distance queries
and operations per addition.

If $q=n$, each site is a center.  Otherwise, suppose a site is
farther than $\rho$ from the final center set.  That site was also
farther than $\rho$ from every earlier center set.  Each center
after the first was therefore chosen at distance greater than
$\rho$ from all centers already chosen.  The $q$ centers together
with the uncovered site form a set of $q+1$ sites with pairwise
distances greater than $\rho$.  Since $q=\lceil 2k/\delta\rceil$,
this contradicts Lemma~\ref{lem:blockpacking}.
Thus every site lies within $\rho$ of its center, and the edges
from each center to its assigned sites connect its block.
\end{proof}

Two sites in the same block may be as far as $2\rho$ apart.
Lemma~\ref{lem:merge} needs only the short edges to their center.
Thus we can partition at most $\lceil 2k/\delta\rceil$ blocks
instead of $n$ individual sites and still achieve latency at most
$(1+\delta)L^*$ with shortest tours.

\subsection{Transferring TSP approximations}
\label{sec:transfer}

The block construction gives an assignment whose value is within
a factor $1+\delta$ of the unrestricted optimum.  If each supplied
tour is within a factor $\gamma$ of a shortest tour for its group,
the solution on those tours has value at most $\gamma$ times the
assignment value.

We follow the approach of Afshani
et~al.~\citep[Theorem~9, p.~2:11]{AfshaniBBGLNRSWY2022}, who use
a minimum spanning tree to identify blocks of sites that can be
kept together in a near-optimal assignment.  Their separation
argument provides the foundation for our approximation algorithm.

There is a subtle distinction between forming the blocks and
combining them into groups.  While their blocks are connected
subtrees of the minimum spanning tree, a group may need to contain
several blocks whose union is disconnected in that tree.
Appendix~\ref{sec:mst} illustrates this distinction with a four-site
example.  We therefore consider arbitrary unions of blocks.
This increases the running time but allows us to establish the
desired approximation guarantee.  By Theorem~\ref{thm:main} we can
compare our patrol directly with the unrestricted optimum.

\begin{theorem}[Approximation by tours]\label{thm:transfer}
Suppose that a deterministic TSP algorithm returns a tour of length
at most $\gamma\tsp(S)$ for every nonempty $S\subseteq P$.  Let
$T_\gamma(n)$ bound its running time on inputs of at most $n$ sites.
For $0<\delta\le1$, let $q=\min\{n,\lceil 2k/\delta\rceil\}$.
We can compute a patrol of latency at most $\gamma(1+\delta)\OPT_k(P)$
in time
\begin{equation}\label{eq:time}
  O\bigl(nq+2^q(n+T_\gamma(n)+\operatorname{poly}(q,k))\bigr)
  =2^{O(k/\delta)}\bigl(n+T_\gamma(n)\bigr).
\end{equation}
Outside the TSP calls, distance queries, arithmetic and comparisons
take unit time.
\end{theorem}

\begin{proof}
If $k\ge n$, station at least one robot at each site.  Otherwise
let $L^*=\OPT_k(P)$ and form the blocks of Lemma~\ref{lem:blocks}.
For each nonempty $A\subseteq[q]$, compute a tour of $P_A$ and
record its actual length $\ell(A)$.  Apply Proposition~\ref{prop:fast}
to find a partition and team sizes attaining the minimum solution
value $D([q],k)$ on these tours.

For comparison, take the assignment from Lemma~\ref{lem:merge},
whose value with shortest tours is at most $(1+\delta)L^*$.
\notanchor{blockteam}%
Using the computed tours for its groups gives a solution.  For each
group $P_A$ with team size $m_A$, we have
$$
  \frac{\ell(A)}{m_A}
  \le \gamma\frac{\tsp(P_A)}{m_A}
  \le \gamma(1+\delta)L^*.
$$
The maximum of the left-hand ratios is the value of this solution.
The minimum $D([q],k)$ is at most that value and hence at most
$\gamma(1+\delta)L^*$.
\notanchor{realized}%
To realize a minimizing solution, consider each group in turn.
If the group contains just one site, station all its robots there.
For every other group, space its robots evenly on the supplied
tour and let them move at unit speed in the same direction.
The equal-spacing argument of Section~\ref{sec:finite} gives latency
at most $D([q],k)$ even when a supplied tour is longer than a
shortest one.

Forming the blocks takes $O(nq)$ time.  For each of the $2^q-1$
nonempty unions, we make one TSP call and spend $O(n)$ time listing
the sites and measuring the tour.  We access the original distances
by index.  The algorithm of Proposition~\ref{prop:fast} takes
$2^q\operatorname{poly}(q,k)$ operations.  Adding these costs and
using $q\le\lceil 2k/\delta\rceil$ gives~\eqref{eq:time}.
\end{proof}

\paragraph{Randomized tour algorithms.}
We compute tours for $2^q-1$ unions, yet we need the approximation
guarantee for at most $k$ of them.  To see why, fix an assignment
from Lemma~\ref{lem:merge} before the first random call.  Only its
groups enter the comparison in the proof of Theorem~\ref{thm:transfer}.
The algorithm need not know this assignment.

\notanchor{probability}%
Suppose that every run returns a valid tour and that its length
is at most $\gamma$ times the optimum with probability at least
$p_0>0$, a constant independent of the instance and accuracy.
\notanchor{amplification}%
For each union, keep the shortest tour from
$b=\lceil\ln(3k)/p_0\rceil$ independent runs.  For a given group,
all runs miss the guarantee with probability at most $(1-p_0)^b$.
By a union bound, the probability that this happens for some group
of the fixed assignment is at most
$$
  k(1-p_0)^b\le k e^{-bp_0}\le 1/3.
$$
Thus the patrol meets the bound of Theorem~\ref{thm:transfer} with
probability at least $2/3$.  The value of the solution on the fixed
assignment bounds $D([q],k)$ from above, regardless of the tours for
other unions.  The factor $b=O(\log(k+1))$ for repeated calls and
length measurements is absorbed by $2^{O(k/\delta)}$ in~\eqref{eq:time}.

\notanchor{expected}%
Some TSP schemes bound the expected tour length.
Consider a set
$S$ of at least two sites and a target ratio $1+\eta$ with $\eta>0$.
Suppose that the random tour length $\ell$ satisfies
$\mathbf{E}[\ell]\le(1+\eta/2)\tsp(S)$.  Markov's inequality
applied to the nonnegative excess $\ell-\tsp(S)$ gives
$$
  \Pr[\ell>(1+\eta)\tsp(S)]
  \le\frac{\mathbf{E}[\ell-\tsp(S)]}{\eta\tsp(S)}\le\frac12.
$$
We can therefore take $p_0=1/2$.  We solve singletons directly.

We now apply Theorem~\ref{thm:transfer} in two computational models.
For Euclidean sites in fixed dimension, we obtain a randomized
approximation scheme on the real-RAM for fixed $k$.  For general
metrics given by rational distance matrices, we obtain a deterministic
approximation ratio strictly below $3/2$ in the bit model.

\notanchor{schemes}%
For every fixed $\eps>0$, a polynomial-time approximation scheme
(PTAS) finds a $(1+\eps)$-approximation in polynomial time.
In an efficient PTAS (EPTAS) the degree of the polynomial is
independent of $\eps$.

Even for rational coordinates, a tour length $\ell(A)$ can be
irrational.  On the real-RAM we can sum Euclidean distances and
compare the candidate deadlines $\ell(A)/j$ exactly.  For a given
deadline~$L$, comparisons of $\ell(A)$ with $jL$ determine the
minimum team size, capped at $k+1$.  Thus the subset convolution
in Section~\ref{sec:fast} operates entirely on integer costs.

\begin{corollary}[Euclidean patrolling]\label{cor:euclidean}
For $n\ge2$ sites in fixed dimension $d\ge2$ and $0<\eps\le1$, a
randomized real-RAM algorithm finds a patrol of latency at most
$(1+\eps)\OPT_k(P)$ with probability at least $2/3$ in time
$$
  2^{O_d(k/\eps)}
  \bigl(2^{O_d(1/\eps^{d-1})}n
  +\operatorname{poly}_d(1/\eps)\,n\log n\bigr).
$$
In the plane the bound is $2^{O(k/\eps)}n\log n$.  For fixed $k$
and $d$ this is a randomized EPTAS.  For fixed $k$, $d$ and $\eps$,
the running time is $O(n\log n)$.
\end{corollary}

\begin{proof}
Choose $\delta=\eps/3$ for the blocks and $\eta=\eps/3$ for the
tour error.  The randomized version of Theorem~\ref{thm:transfer}
gives the desired ratio since
$$
  (1+\eta)(1+\delta)=(1+\eps/3)^2\le1+\eps.
$$
Use the Euclidean TSP scheme of Kisfaludi-Bak, Nederlof and
W\k{e}grzycki~\citep[Theorem~1.1]{KisfaludiBakNW2025}.  For a
guarantee in expectation, use accuracy $\eta/2=\eps/6$ and apply
the preceding argument.  A run on at most $n$ points takes time
$$
  2^{O_d(1/\eps^{d-1})}n+\operatorname{poly}_d(1/\eps)\,n\log n.
$$
We form the blocks by Lemma~\ref{lem:blocks} without computing a
Euclidean minimum spanning tree.  Substitution in~\eqref{eq:time}
gives the stated bound, including the repetitions.  In the plane
$d-1=1$, so $2^{O(k/\eps)}$ absorbs both factors depending on $\eps$.
\end{proof}

The derandomization after Theorem~1.1 of~\citep{KisfaludiBakNW2025}
tries all shifts of the dissection.  It gives a deterministic version
with an extra factor $n^d$ in the bound above.  On a real-RAM
with atomic floor or modulo operations, Theorem~1 of M\"omke and
Zhou~\citep{MomkeZ2025} gives the randomized bound
$2^{O_d(k/\eps+1/\eps^{d-1})}n$ by the same reduction.

For general metrics, given a TSP approximation ratio $\gamma<3/2$,
we choose the block parameter $\delta$ so that $\gamma(1+\delta)<3/2$.

\begin{corollary}[General metrics]\label{cor:metric}
There is an absolute constant $c>10^{-36}$ such that, given a
rational distance matrix, a deterministic algorithm finds a patrol
of latency at most $(3/2-c/2)\OPT_k(P)$ in time $2^{O(k)}$ times
a polynomial in the input size.
\end{corollary}

\begin{proof}
For metric TSP on at least three sites, Karlin, Klein and Oveis
Gharan~\citep[Theorem~1.1 of the full version]{KarlinKO2023}
give a deterministic
polynomial-time algorithm that returns a tour of length at most
$3/2-c_0$ times the optimum of the subtour relaxation, for an
absolute constant $c_0>10^{-36}$.  Every tour is feasible for the
relaxation, so its optimum is at most the length of a shortest tour.
We can solve the relaxation in polynomial time by minimum-cut
separation.  We solve instances with one or two sites directly.

\notanchor{saving}%
Fix a rational $c$ with $10^{-36}<c<c_0$.  Apply
Theorem~\ref{thm:transfer} with $\gamma=3/2-c$ and $\delta=c/3$.
The approximation ratio is at most
$$
  (3/2-c)(1+c/3)=3/2-c/2-c^2/3\le3/2-c/2.
$$
The tour lengths are sums of at most $n$ rational input distances,
so they have polynomial bit length.  As in Proposition~\ref{prop:fast},
the remaining arithmetic takes polynomial time per operation.
The exponential factor in~\eqref{eq:time} is $2^{O(k/c)}=2^{O(k)}$
since $c$ is fixed.
\end{proof}

The dependence on $1/c$ makes this bound primarily of theoretical
interest.

\subsection{One robot per tour}
\label{sec:cover}

How much can we lose if we give each group just one robot?
\notanchor{cover}%
Let $C_k(P)$ be the minimum length of the longest tour in a cover
of $P$ by at most $k$ tours, with no prescribed starting sites.
This is the unrooted min--max $k$-cycle cover problem.

We may assume that the tours partition the sites.  Assign each site
to one tour that visits it, shortcut the other occurrences and
discard empty tours.  For $k\le n$ we can obtain exactly $k$ groups
by splitting off singletons, as observed by
Yuan et~al.~\citep[Lemma~1]{YuanCLZ2022}.  Neither operation
increases the length of the longest tour.

The following comparison is due to Afshani
et~al.~\citep[Lemma~9]{AfshaniBBGLNRSWY2020}.

\begin{proposition}[Cycle covers]\label{prop:cover}
For every finite nonempty metric space $P$ and every $k\ge1$,
$$
  \OPT_k(P)\le C_k(P)\le 2\OPT_k(P).
$$
Consequently, an $\alpha$-approximation for cycle cover gives a
$2\alpha$-approximation for patrolling.
\end{proposition}

\begin{proof}
For the first inequality, have one robot repeat each tour of an
optimal cover.  Any spare robots can stay still.

Conversely, let $L=\OPT_k(P)$ and take an optimal assignment from
Theorem~\ref{thm:main}.  A group with $r$ robots has a shortest
tour of length at most $rL$.  Keep singleton tours.  Divide each
other tour into $r$ arcs of equal length.  Each arc has length at
most $L$, so traversing it and retracing it gives a closed walk of
length at most $2L$.  Discard arcs without sites and shortcut each
remaining walk to the sites it visits.  This gives at most $r$
tours for the group and at most $k$ tours in total.
\end{proof}

Even with two robots, the ratio can approach two.
Consider a variant of the regular polygon example of Afshani
et~al.~\citep[Figure~1]{AfshaniBBGLNRSWY2021}.  Take a cycle with
$2m+1$ unit edges, where $m\ge1$.  Number its vertices modulo
$2m+1$ and give the vertex set $P$ the shortest-path metric.

In any cover by at most two tours, one tour visits a set $S$ of
at least $m+1$ vertices.  Shift $S$ forward by $m$ steps around
the cycle.  The sets $S$ and $S+m$ must intersect since their
sizes sum to at least $2m+2$.  Thus $S$ contains two vertices at
distance $m$.  Each of the two arcs between them on the tour has
length at least $m$, so the tour has length at least $2m$.
Conversely, split the cycle into consecutive groups of $m+1$ and
$m$ vertices.  Walking out and back in each group gives tours of
length at most $2m$.  Hence $C_2(P)=2m$.

A shortest tour of all sites has length $2m+1$ since every step
has length at least one and the cycle attains this bound.  By
Theorem~\ref{thm:main}, we need only compare sharing this tour
with giving each robot its own tour.  Thus
$$
  \OPT_2(P)=\min\{\tsp(P)/2,C_2(P)\}=(2m+1)/2.
$$
The ratio $C_2(P)/\OPT_2(P)=4m/(2m+1)$ tends to two.

\section[Consequences and limits]{Consequences and limits of cyclicity}
\label{sec:discussion}

\subsection{Two robots on graphs of bounded treewidth}
\label{sec:width}

On a tree with every vertex monitored, Chen
et~al.~\citep[Corollary~5]{ChenHHY2026} compute the minimum number of
robots for a positive deadline in $O(n)$ arithmetic operations.
For graphs of bounded treewidth with unit edge lengths, Aaron
et~al.~\citep{AaronHKL2023} give $n^{O(k)}$ algorithms for covering the
vertices by $k$ walks of minimum maximum length, either with free
endpoints or with all walks starting and ending at a common depot
specified in the input.

Here the edge lengths are given in binary and there is no prescribed
depot.  For a deadline $L$, two robots may follow separate closed
walks of length at most $L$ each or share a tour of length at most
$2L$.  In either case the total length is at most $2L$.

Our reduction uses two cycles joined by paths.  A robot that reaches
the middle vertex of a joining path can turn back or continue to the
other cycle at the same cost.  We choose $L$ so that one lap of each
cycle and one round trip to each middle vertex cost exactly $2L$.
We then use parity to show that the robot must turn back.

\begin{theorem}\label{thm:width}
Deciding whether two robots can meet a given deadline is NP-complete
even on connected planar graphs of maximum degree three and treewidth
at most four, with a site at every vertex.  The edge lengths and the
deadline are positive integers given in binary.
\end{theorem}

\begin{proof}
For membership in NP, compute the shortest-path distances and use
Proposition~\ref{prop:np}.

\notanchor{partition}%
For NP-hardness we reduce from
\textsc{Partition}~\citep[Problem~20]{Karp1972}.
Given positive integers $w_1,\ldots,w_m$ with sum $S$, we ask
whether some of them sum to $S/2$.  We may assume that $m\ge3$
and $\max_i w_i\le S/2$.  We can check lists of fewer than three
entries directly, and an entry greater than $S/2$ rules out a
partition.  In these cases we replace the list by $(1,1,2)$
for a yes-instance or $(1,1,1)$ for a no-instance.

\notanchor{spokes}%
Start with two disjoint cycles $u_1,\ldots,u_m$ and
$v_1,\ldots,v_m$ in the indicated order.  Replace each of the
$2m$ cycle edges by a path of three unit edges, introducing $4m$
interior vertices in all.  For each $i$ add a vertex $x_i$ and
join it to $u_i$ and $v_i$ by two edges of length $w_i$ each.
We call these edges the \emph{spokes} at $x_i$.  Every vertex
is a site.  Set the deadline to
$$
  L=3m+S.
$$
The graph has $7m$ vertices, and all numbers have polynomial bit
length.

\begin{figure}[htbp]
\centering
\includegraphics{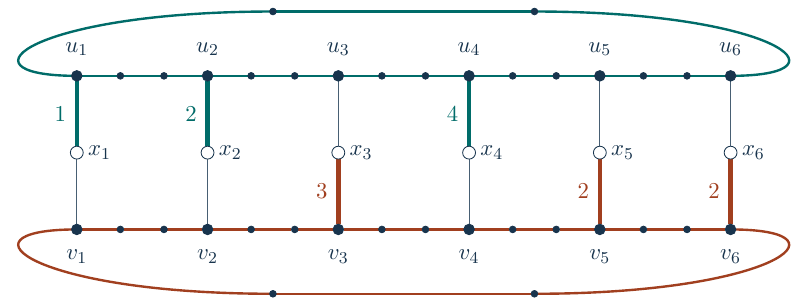}
\caption{The instance $(1,2,3,4,2,2)$.  In each column both spokes
have the length shown.  Each robot goes once around its cycle and
traverses each thick spoke on its side twice.  The thick spokes
have total length $1+2+4=7$ above and $3+2+2=7$ below.
Both walks have length $18+2\cdot7=32$.}
\label{fig:prism}
\end{figure}

\notanchor{bags}%
The graph is a subdivision of a prism, hence connected, planar and
of maximum degree three.  To bound its treewidth, first consider
the prism before subdivision.  Write $U_i=\{u_i,v_i\}$ for
column~$i$.  We keep $U_1$ in every bag of a path decomposition
and sweep through the other columns one vertex at a time.
For $i=2,\ldots,m-1$ in order, use the two consecutive bags
$$
  U_1\cup U_i\cup\{u_{i+1}\},
  \qquad U_1\cup\{v_i\}\cup U_{i+1}.
$$
Every prism edge has both ends in some bag, including the edges
back to $U_1$, and the bags containing any one vertex are consecutive.
For each subdivided edge attach a leaf bag containing its two ends
and its new interior vertices to a bag containing both ends.
All bags have size at most five, so the treewidth is at most four.

Suppose first that $\sum_{i\in I}w_i=S/2$ for some $I\subseteq[m]$.
Give one cycle to each robot.  For each $i\in I$, the first robot
takes the detour from $u_i$ to $x_i$ and back.  For each $i\notin I$,
the second robot takes the detour from $v_i$ to $x_i$ and back
(Figure~\ref{fig:prism}).  Each walk has length $3m+2(S/2)=L$.
Together the walks cover all vertices, so repeating them meets the
deadline.

Conversely, suppose the deadline is feasible.
Theorem~\ref{thm:main} gives either one tour of length at most
$2L$ or two tours of length at most~$L$ each.  Replacing each tour
edge by a shortest path gives closed walks covering all vertices.

First we show that each walk visits some $u_i$ or $v_i$.  Otherwise
a walk could cover both interior vertices of a three-edge path
without entering it from either endpoint.  For a single walk the
claim is immediate.  Suppose that one of two walks avoids all
vertices $u_i$ and $v_i$.  Deleting them leaves the isolated vertices
$x_i$ and $2m$ disjoint edges between pairs of interior vertices.
Thus this walk visits at most one $x_i$ and at most two interior
vertices.  The other walk must enter and leave at least $m-1$ of
the $x_i$, spending at least $2(S-\max_i w_i)\ge S$ on spokes.
It must also visit at least $4m-2$ interior vertices.  Each such
vertex requires a separate arrival along a unit edge.  Since $m\ge3$,
the length of this walk is at least
$$
  S+4m-2>S+3m=L,
$$
a contradiction.

Count the traversals of each edge over all walks.  Every vertex
has even degree with these multiplicities because the walks are
closed.  On a three-edge path along a cycle, the counts on adjacent
edges sum to the degree of their common interior vertex.  Thus all
three counts have the same parity.  At least two edges are used,
since the walks must reach both interior vertices from the ends
of the path.
If the counts are even, their sum is at least four.  If they are
odd, their sum is at least three, with equality only when each
edge is used once.

Each $x_i$ must also be entered and left, at a cost of at least
$2w_i$.  Thus the total length of the walks is at least
$$
  \underbrace{2m\cdot3}_{\text{cycles}}
  +\underbrace{2S}_{\text{spokes}}=2L.
$$
Since the total length is at most $2L$, every lower bound is tight.

We can now recover the partition from the edge counts.
Each edge of the subdivided cycles is used once, so the cycles
contribute degree two at every $u_i$ and $v_i$.  The spoke at each of
these vertices must therefore be used an even number of times.
The two traversals at $x_i$ must use the same spoke.  Hence each
visit to $x_i$ is a detour, and no walk crosses between the cycles.

We therefore need two walks, one on each cycle.  Both have length
exactly $L$ since their lengths sum to $2L$.  Let $I$ be the set
of indices of the detours from the first cycle.  Then
$$
  3m+2\sum_{i\in I}w_i=L=3m+S,
$$
so the selected weights sum to $S/2$.
\end{proof}

\subsection{A polynomial-time approximation for arbitrary
\texorpdfstring{$k$}{k}}
\label{sec:mstapprox}

An optimal patrol on a minimum spanning tree (MST) of $P$ gives
a $4k/(k+1)$-approximation in the original metric.

\notanchor{cocycle}%
Pasqualetti et~al.~\citep[Lemma~VII.7]{PasqualettiFB2012} used a
path cover to obtain an $8$-approximation for refresh time on
roadmaps.  Gao et~al.~\citep{GaoZFWC2016,GaoFWC2022} gave the
$4$-approximation \emph{CoCycle} for cooperative sweep coverage.
After each edge addition in Kruskal's algorithm that leaves at most
$k$ components, they allocate the robots to minimize the maximum
tree weight per robot~\citep[Definition~7 and Algorithm~2]{GaoFWC2022}.
The simplest version of CoCycle doubles the edges of the best
forest and shortcuts the resulting walks.

Every intermediate forest in a run of Kruskal's algorithm can be
obtained by deleting edges of the final MST.
Chen et~al.~\citep{ChenHHY2026} give a polynomial-time algorithm
that optimizes over all ways of cutting a given tree with rational
edge lengths.  We prove the bound for this algorithm and then show
why CoCycle achieves the same guarantee for $k<n$.

\begin{theorem}\label{thm:mstapprox}
For every $k\ge1$, an optimal patrol on any minimum spanning tree
of $P$ has latency at most
$$
  \frac{4k}{k+1}\OPT_k(P).
$$
Given a rational distance matrix and $k$ in binary, we can compute
such a patrol in polynomial time.
\end{theorem}

\begin{proof}
For $k\ge n$, station a robot at every site and assign any spare
robots to the first site.  We record the team sizes in binary.
Assume henceforth that $k<n$.
\notanchor{treeforest}%
Let $T$ be any MST.  For each component~$R$ of a forest obtained
by deleting edges of $T$, let $w(R)$ be its total edge length and
$m_R$ its number of robots.  Since every vertex is a site, Chen
et~al.~\citep[Theorem~1]{ChenHHY2026} show that the optimum on $T$ is
the minimum of
$$
  \max_R\frac{2w(R)}{m_R}
$$
over these forests and positive integer team sizes with
$\sum_R m_R\le k$.  On a nontrivial component~$R$, the robots
move at unit speed, equally spaced on a depth-first tour of length
$2w(R)$.  Robots assigned to a singleton stay there.  This patrol
also works in the original metric since each tree edge retains its
length.

To bound the optimum on $T$, we need only exhibit one forest and
one allocation of robots.  Choose an assignment attaining the
minimum in~\eqref{eq:cyc} for the original metric.  By
Theorem~\ref{thm:main}, its value is $L^*=\OPT_k(P)>0$.  Give each
team of $r$ robots a shortest tour of its group.  Its length is at
most $rL^*$, so the total length of all tours is at most $kL^*$.

\notanchor{treethreshold}%
We have $k$ robots but divide the budget into $k+1$ equal shares
of size
$$
  \tau=\frac{kL^*}{k+1}.
$$
Why can we afford an extra share?  We will assign each component
strictly fewer robots than its number of shares.  The total number
of robots will therefore be strictly less than $k+1$.  Since it is
an integer, it is at most $k$.

Delete from $T$ all edges longer than $\tau$.
Sites in different components have
distance greater than $\tau$, since otherwise we could replace a
longer edge on their tree path and decrease the weight of $T$.
Each component is itself an MST on its vertices, since a lighter
tree on those vertices would also improve $T$.

\paragraph{Charging the entering edges.}
Consider a tour that visits several components.  Cut the tour at
every edge that crosses between components.  The remaining pieces
are paths, possibly single sites.  Give each path its own length
plus the length of the crossing edge by which the tour enters it
(Figure~\ref{fig:tour-budget}).  The entering edge alone costs
more than $\tau$.  Since the tour is closed, every piece has such
an edge and we charge each crossing edge exactly once.

\begin{figure}[htbp]
\centering
\includegraphics{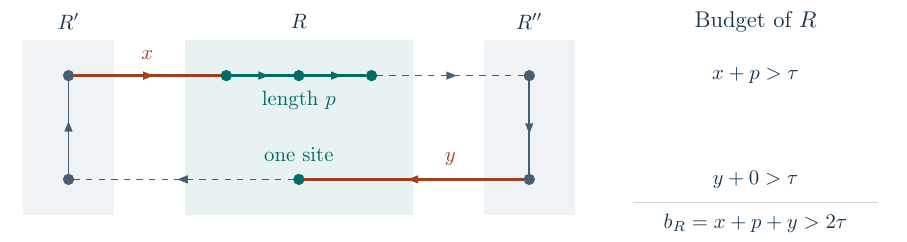}
\caption{A tour enters component~$R$ twice.  The upper path receives
its length $p$ plus the length $x$ of its entering edge.  The lower
piece consists of a single site and receives $y$.  Each dashed edge
counts toward the budget of the component it enters.}
\label{fig:tour-budget}
\end{figure}

A tour that stays in one component forms a single piece there.
Give it the full budget $rL^*$ of its team.  Even for a singleton
this gives the piece more than $\tau$, since $rL^*\ge L^*>\tau$.

\notanchor{treebudget}%
Let $s_R$ be the number of pieces in component~$R$ and $b_R$ their
total budget.  In Figure~\ref{fig:tour-budget}, $s_R=2$ and
$b_R=x+p+y>2\tau$.  In general,
$$
  s_R\tau<b_R,\qquad \sum_R b_R\le kL^*=(k+1)\tau.
$$

We use these budgets to allocate the robots.
Give component~$R$ the largest integer number of robots strictly
below $b_R/\tau$, namely
$$
  m_R=\left\lceil\frac{b_R}{\tau}\right\rceil-1.
$$
Since $s_R\tau<b_R$, we have $m_R\ge s_R$, so there is at least
one robot per piece.  Moreover,
$$
  \sum_R m_R<\sum_R\frac{b_R}{\tau}\le k+1.
$$
Thus at most $k$ robots suffice.

To bound the latency in each component, we first connect its pieces.
The pieces in $R$ partition its vertices and have total length at
most $b_R$.  We can connect them with $s_R-1$ edges of $R$, each
of length at most $\tau$.  Indeed, identifying the vertices of each
piece in $R$ gives a connected graph on $s_R$ vertices, so we can
take a spanning tree of this graph.  The pieces and the chosen edges
together span $R$.  Since $R$ is an MST, its weight is at most
their total length.

By maximality of $m_R$, the pieces cost at most
$b_R\le(m_R+1)\tau$.  Connecting them costs at most
$(m_R-1)\tau$ since $s_R\le m_R$.  Adding the two bounds gives
$$
  w(R)\le b_R+(s_R-1)\tau
  \le(m_R+1)\tau+(m_R-1)\tau=2m_R\tau.
$$
Thus every component has $2w(R)/m_R\le4\tau=4kL^*/(k+1)$.

It remains to bound the running time.
The algorithm needs neither $L^*$ nor the tours used in the proof.
Prim's algorithm finds $T$ in $O(n^2)$ operations on the distance
matrix.
\notanchor{treeweight}%
Multiply the edge lengths of $T$ by the product of their denominators
and let $W$ be the sum of the resulting integer lengths.
By Chen et~al.~\citep[Theorem~7]{ChenHHY2026}, finding an optimal
patrol on the scaled tree takes $O(n\log(2+Wk)+k)$ arithmetic
operations.  Since $k<n$, the total is
$$
  O\bigl(n^2+n\log(2+Wk)\bigr).
$$
Scaling preserves the optimal forest and team sizes.  The bit length
of the scaling factor is at most the sum of the bit lengths of the
denominators.  Thus $W$ has polynomial bit length.  As Chen et~al.\
explain after their Theorem~7, the exact computation takes polynomial
time in the bit model.
\end{proof}

\paragraph{Comparison with CoCycle.}
CoCycle skips the initial forest of isolated vertices.  We therefore
handle $k\ge n$ separately by stationing at least one robot at each
site, which gives latency zero.
For $k<n$, run CoCycle and let $T$ be the MST it constructs.
After processing all edges of length at most $\tau$, Kruskal's
algorithm has exactly the forest used in the proof.  This forest
has at most $k<n$ components, so Kruskal's algorithm has added at
least one edge.  CoCycle therefore considers this forest and
optimizes its allocation.  Choosing the best stage, doubling the
edges and shortcutting give the same $4k/(k+1)$ guarantee.

Even without cyclicity, keeping the term $-1$ in the estimate of
Gao et~al.~\citep[equation~(14)]{GaoFWC2022} gives a factor of
$4-2/k$.  To see this directly, take any patrol meeting a deadline
$L>0$ and choose one visit to each site in $[0,L]$.  As in the
shortcutting arguments of Afshani
et~al.~\citep[proof of Lemma~8]{AfshaniBBGLNRSWY2020} and Zhao
et~al.~\citep[Lemma~1]{ZhaoSKZHS2026}, list the chosen sites of
each robot in time order.  By the speed bound, this partitions
the sites into at most $k$ paths of length at most $L$ each.

Now stop Kruskal's algorithm after processing all edges of length
at most $L$.  Each path lies in one component.  If $R$ contains
$s$ paths, joining them takes only $s-1$ additional edges, so
$w(R)\le sL+(s-1)L$.  Giving $R$ one robot per path yields
$$
  \frac{2w(R)}{s}\le(4-2/s)L\le(4-2/k)L.
$$
Taking the infimum over feasible $L$ gives the earlier bound.
Cyclicity lets us lower the threshold from $L^*$ to $\tau$ because
each piece of a split tour has an entering edge.

For Euclidean sites with rational coordinates, we can compute an MST in
polynomial time in the bit model by comparing squared distances.
These are rational and have polynomial bit length.  Testing a
deadline $L$ for $m$ robots on a component of weight $w$, however,
requires comparing $2w$ with $mL$.  This involves a sum of square
roots.  The polynomial bound in Theorem~\ref{thm:mstapprox} assumes
rational distances.

\subsection{What changes when sites have priorities}\label{sec:weighted}

Priorities can enter a patrolling problem in two different ways.
They can determine how often each site must be visited, or how much
we gain by covering it.  In the first case, sites may have different
deadlines and cyclicity can fail even for one robot.  In the second
case, all covered sites share a common deadline, so we can apply the
cyclicity theorem to any chosen subset of sites.

\notanchor{weighted}%
In the first model, each site~$v$ has a priority $w_v>0$.
Let $\lambda_v(f)$ be the
supremum of the visit gaps at $v$ in patrol~$f$, including the wait
for the first visit.  The \emph{weighted latency} of $f$ is
$$
  \lambda_w(f)=\max_{v\in P}w_v\lambda_v(f).
$$
Alamdari, Fata and Smith~\citep[Lemma~2.4]{AlamdariFS2014} showed
that even for one robot, repeating a shortest tour can lose a
factor growing with the number of sites.

Three sites suffice to see what goes wrong.  Consider one robot
and three sites $x,y,z$ at pairwise distance one, with priorities
$2,1,1$, respectively.  Repeating any shortest tour at unit speed
gives a gap of three at $x$ and hence weighted latency six.
Instead, have the robot repeat the walk
$$
  x\longrightarrow y\longrightarrow x
  \longrightarrow z\longrightarrow x
$$
at unit speed.  The gaps at $x,y,z$ are $2,4,4$, so the weighted
latency is four.

Four is optimal.  In any one-robot patrol $f$ of finite weighted
latency, the robot visits $y$ at some time $t\ge1$.  Since
$d(x,y)=1$, the robot cannot visit $x$ at any time in $(t-1,t+1)$.
Thus $\lambda_x(f)\ge2$ and $\lambda_w(f)\ge4$.

This optimal patrol is periodic.  What happens if we replace its
closed walk by a shortest tour, as in Section~\ref{sec:idea}?
Shortcutting $y\to x\to z$ to $y\to z$ shortens the period from
four to three.  It also removes one of the two visits to $x$ per
period, so the gap at $x$ grows from two to three and the weighted
latency rises to six.  The argument in~\eqref{eq:duration} relies
on a common deadline.  A weighted latency bound $L$ gives each
site~$v$ its own deadline $L/w_v$.

\notanchor{budget}%
In weighted budgeted sweep coverage, as defined by Zhao
et~al.~\citep[Definition~1]{ZhaoSKZHS2026},
all sites have the same deadline $L>0$.  Covering site~$v$ earns
a benefit $b_v\ge0$.  A site is covered if every closed interval
of length $L$ contains a visit to it by some sensor.  With $k$
sensors of unit maximum speed, the maximum total benefit is
$$
  \max\left\{\,\sum_{v\in S}b_v\;\middle|\;
  \varnothing\ne S\subseteq P,\ \CYC_k(S)\le L\,\right\}.
$$
Indeed, a schedule covering $S$ gives a patrol of $S$ with latency
at most $L$ by Lemma~\ref{lem:windows}.  The sensors may travel
through sites outside $S$, but the distances within $S$ are
unchanged.  Thus Theorem~\ref{thm:main} applies in the ambient
metric as explained in Section~\ref{sec:finite}, giving
$\CYC_k(S)\le L$.  Conversely, if $\CYC_k(S)\le L$, an optimal
cyclic patrol of $S$ covers every site in $S$.  Each sensor can
start at its first scheduled site and wait there until its
prescribed arrival time.  Any additional sites covered can only
increase the benefit.  Since a singleton is always feasible, we
lose nothing by requiring $S$ to be nonempty.

\begin{corollary}[Exact sweep coverage]\label{cor:sweep}
Given a rational distance matrix, nonnegative rational benefits
and a positive rational deadline, we can compute an optimal sweep
coverage schedule for $k$ sensors of unit maximum speed in
$O^*(2^n)$ time.
\end{corollary}

\begin{proof}
For $k\ge n$, station a sensor at every site.  Otherwise, use
singleton blocks and compute shortest tours as in
Section~\ref{sec:fast}.  Since the deadline $L$ is given, we need
only one deadline test.  It computes $H_n(S)$ simultaneously for
all $S\subseteq P$.  For every nonempty $S$, the partition
criterion gives
$$
  H_n(S)\le k\quad\Longleftrightarrow\quad\CYC_k(S)\le L.
$$
Scan the table for a nonempty set $S$ of maximum benefit among
those with $H_n(S)\le k$.  Start the reconstruction in the proof
of Proposition~\ref{prop:fast} with $U=S$.  The proposition gives
the $O^*(2^n)$ bound for computing the tours, testing the deadline
and recovering the patrol.  The scan takes only polynomial time
per subset since each benefit sum has polynomial bit length.
\end{proof}

\subsection{Compact sets of sites}\label{sec:compact}

Collins et~al.~\citep[Section~3]{CollinsCGKKKMM2013} studied robots
patrolling designated intervals of a cycle.  They prove that one of
two strategies is optimal.  Either each robot moves back and forth
on its own arc or all robots move around the cycle at equal spacing.
Their lower bound uses at most $2k+1$ critical points.
On a geometric tree, Czyzowicz et~al.~\citep{CzyzowiczKKT2017} obtain an
optimal patrol when every
point of every edge must be visited.  This requirement includes the
interiors of edges that a patrol of the vertices alone could omit.

\notanchor{compact}%
We allow any nonempty compact set $K$ in a geodesic metric space
$X$.  Thus any two points of $X$ can be joined by a shortest path.
The robots move in $X$ subject to~\eqref{eq:speed}.  We take the
supremum of the visit gaps over $K$ and write $\OPT_k(K)$ for the
infimum of this latency over all patrols.

\begin{theorem}\label{thm:compact}
For every such $K$ and every $k\ge1$,
$$
  \OPT_k(K)=
  \sup_{\substack{\varnothing\ne F\subseteq K\\ F\text{ finite}}}
  \OPT_k(F).
$$
If this value is finite, an optimal patrol consists of at most
$k$ teams, each equally spaced on a closed rectifiable curve.
A curve of length zero represents a stationary team.
\end{theorem}

The supremum need not be attained by a finite sample.  Take one
robot and the unit circle in the Euclidean plane, allowing the
robot to travel along chords.  Every finite sample has a tour
shorter than $2\pi$ by joining its points in circular order.
For $n\ge3$ equally spaced points, however, every tour has length
at least $2n\sin(\pi/n)$, since each step spans at least one side
of the regular polygon.  These lower bounds tend to $2\pi$.

The proof in Appendix~\ref{sec:compactproof} takes limits of the
visit parameters on the tours of finite samples.  This allows the
ambient space to be noncompact.  In particular, $K$ admits a patrol of
finite latency exactly when some closed curve of finite length
contains $K$.  Indeed, we can join finitely many such curves by
out-and-back trips, and one robot can repeat the resulting walk.
In the plane this existence question is the analyst's traveling
salesman problem.  Jones~\citep{Jones1990} characterized the compact
sets contained in a rectifiable curve in terms of how closely they
fit lines at different scales.  One can always close such a curve
by joining its endpoints.

\begin{corollary}\label{cor:compacthorizon}
Let $L>0$ and $H=(1+k/2)L$.  If $k$ robots visit every point of
$K$ in every closed window of length $L$ in $[0,H]$, then $k$
robots can meet the deadline forever on closed curves.
The horizon is sharp even in $\mathbf{R}$.
\end{corollary}

\begin{proof}
For every nonempty finite $F\subseteq K$, the given finite patrol
meets deadline $L$ on $F$.  The proof of Theorem~\ref{thm:horizon} applies
to trajectories in $X$ and gives $\OPT_k(F)\le L$.  Now apply
Theorem~\ref{thm:compact}.  The finite examples proving sharpness
in Section~\ref{sec:horizon} are compact.
\end{proof}

\section{Open questions}
\label{sec:questions}

Can we obtain the guarantee of Theorem~\ref{thm:transfer} with
$\delta=\eps$ using $(k/\eps)^{O(k)}$ TSP calls and, for each
fixed~$k$, additional work polynomial in $n$ and $1/\eps$?
Appendix~\ref{sec:mst} explains why restoring edges of a minimum
spanning tree can miss a necessary grouping.

For variable~$k$, can we reduce the planar running time in
Corollary~\ref{cor:euclidean} from $2^{O(k/\eps)}n\log n$ to
$2^{O(k+1/\eps)}n\log n$?  Does Euclidean patrolling in fixed
dimension admit a PTAS when $k$ is part of the input?

Theorem~\ref{thm:width} uses large edge lengths to encode a partition.
Can we extend the linear-time test of Chen et~al.~\citep{ChenHHY2026}
to graphs of any fixed treewidth with unit edges and a site at
every vertex, given the robot count~$k$ and deadline~$L$?

What structure can replace equal spacing on finite metrics when
robots have different maximum speeds?  On a circle with clockwise
motion and speed limits $1,1/2,\ldots,1/k$, any single team of $r$
equally spaced robots moving in unison has speed at most $1/r$.
With deadline one it can patrol a circumference of at most one.
Resolving a conjecture of Kawamura and
Soejima~\citep[Conjecture~9]{KawamuraS2020}, Haeupler
et~al.~\citep[Theorem~2.4]{HaeuplerKMPP2019} give schedules for these
speeds and the same deadline on circles of unbounded circumference
as $k$ grows.  Take $2k$ equally spaced sites on such a circle of
circumference $C>2$.  In one time unit a single team moving in
unison travels at most one unit in total.  Since consecutive sites
are $C/(2k)$ apart, it visits at most $k+2k/C<2k$ sites.

In the factory, routes can vary while visit times stay periodic.
Which finite instances admit an optimal patrol whose visit times
at some site are not eventually periodic?  Appendix~\ref{sec:octagons}
illustrates both possibilities.

\section*{Acknowledgments}

The National Science and Technology Council of Taiwan supported the
work of Li-Hsuan Chen under grant~\mbox{NSTC 113-2222-E-194-006-MY3}
and the work of Ling-Ju Hung under
grant~\mbox{NSTC 115-2221-E-141-001-MY3}.

We used ChatGPT to help revise the text, code the figures, and
check the proofs for errors.  We take full responsibility for the
paper.

\appendix
\section{Three robots on three octagons}\label{sec:octagons}

When must all three robots share a tour in an optimal assignment?
We determine the critical separation in Section~\ref{sec:octassignments}.
Beyond it, every optimal patrol in the plane eventually follows a
single tour, as we prove in Section~\ref{sec:rigidity}.

\subsection{How the optimal assignment changes}
\label{sec:octassignments}

\begin{figure}[htbp]
\centering
\includegraphics{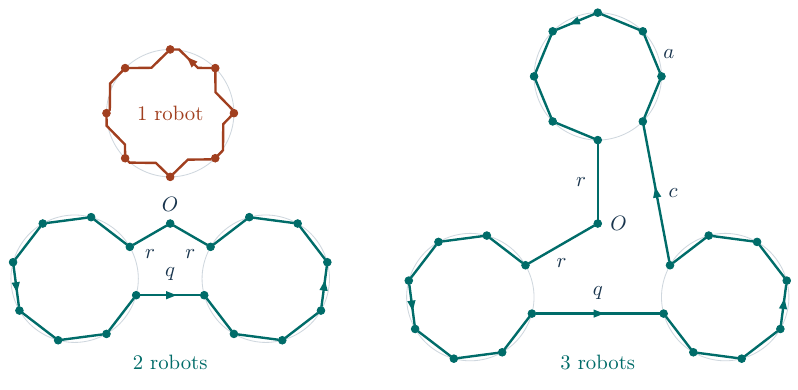}
\caption{Optimal patrols for $s=3$ (left) and $s=4$ (right).
The red route shows one lap with random detours.
The pair starts at $O$ and the midpoint of the bridge of length $q$.
On the right, the robots travel a third of a lap apart.
The thin circles have radius one in both panels.}
\label{fig:octagons}
\end{figure}

\notanchor{octagons}%
In the Euclidean plane, place three unit circles with
centers at the vertices of an equilateral triangle of side $s\ge3$.
On each circle place eight sites at the vertices of a regular octagon,
with one vertex at the point closest to the triangle's center $O$.
Call this vertex the \emph{inward vertex}.  Adding $O$ gives a set
$P$ of $25$ sites.  For $s=3$, every optimal assignment divides the
robots into teams of one and two.  For $s=4$, all three robots must
share a tour in an optimal assignment (Figure~\ref{fig:octagons}).

\notanchor{bridges}%
Call an edge between distinct octagons a \emph{bridge}.  The octagon
side length $a$, the distance $r$ from $O$ to each inward vertex and
the shortest bridge length $q$ are
$$
  a=\sqrt{2-\sqrt2},\qquad r=s/\sqrt3-1,\qquad q=s-2\cos15^\circ.
$$
To see the last formula, orient the line between two circle centers
horizontally, as for the lower pair in the figure.  On each circle
the radius pointing most nearly toward the other center makes an
angle of $15^\circ$ with the horizontal.  The two corresponding
vertices have the same height.  Moving one endpoint of this shortest
bridge to the inward vertex of its octagon gives a bridge of length
$$
  c=\sqrt{(s-\cos15^\circ-\cos30^\circ)^2
  +(\sin15^\circ+\sin30^\circ)^2}.
$$

Both team assignments make sense for every $s\ge3$.
For the moment, replace the zigzag on the left by the perimeter
of the upper octagon.  The two tours then have lengths $8a$ and
$14a+2r+q$.
The tour on the right uses seven sides of each octagon, two edges
of length $r$ at $O$ and bridges of lengths $q$ and $c$.
\notanchor{octlatencies}%
Since $8a<7a+r+q/2$ for $s\ge3$, the respective latencies are
$$
  L_{2+1}=7a+r+q/2,\qquad L_3=7a+(2r+q+c)/3.
$$
We claim that $\OPT_3(P)=\min\{L_{2+1},L_3\}$.

\begin{proof}
By Theorem~\ref{thm:main} we need only compare the three ways to
divide the robots into teams.  We take each tour to visit each
assigned site once in cyclic order.

First consider assignments in which at least one robot works alone.
We have $q>r>q/2$ and $q>a$ for $s\ge3$.  A tour of at least nine
sites has length at least $7a+2r>L_{2+1}$.  Indeed, if it contains
$O$, the two incident edges each cost at least $r$.  Otherwise it
must visit two or more octagons and use at least two bridges.
Of three separate tours, at least one must visit nine or more sites.
If a single robot and a pair attain value at most $L_{2+1}$, the
pair must therefore serve at least $17$ sites.  If their tour
contains $O$, deleting
$O$ leaves a path through at least two octagons, hence at least one
bridge.  If it omits $O$, it visits all three octagons and uses at
least three bridges.  In either case the length is at least
$14a+2r+q=2L_{2+1}$.

\notanchor{octexcess}%
Now suppose all three robots share one tour.
Removing $O$ from a tour of all sites leaves a path on $24$ vertices
with at least two bridges.  Counting two edges at $O$, two bridges
and the remaining $21$ edges gives a lower bound of $2r+2q+21a$.
We show that the tour exceeds this bound by at least $\delta=c-q$.

The difference $\delta$ decreases with $s$, since increasing $s$
increases the horizontal separation in the formula for $c$ by the
same amount as $q$, while the vertical separation stays positive
and fixed.  In particular, $\delta<0.33$ for $s\ge3$ and
$\delta<0.23$ for $s\ge4$.  An octagon diagonal costs at least
$\sqrt2-a>0.33$ more than a side.  Likewise, an edge from $O$ to
any vertex other than an inward vertex exceeds $r$ by at least
$$
  \sqrt{(s/\sqrt3-1/\sqrt2)^2+1/2}-r.
$$
This difference decreases with $s$, exceeds $0.44$ at $s=4$ and
tends to $1-1/\sqrt2>0.23$.  Either kind of edge
therefore supplies the required difference.

We may now assume that the path starts and ends at inward vertices,
uses only sides within each octagon and has no bridge of length
at least $c$.  For each pair of octagons, the only possible bridges
left are the shortest bridge and the one joining the inward vertices.
Indeed, in the horizontal orientation above, all other vertices
project at most $1/2$ toward the opposite center.  A bridge using
one of them has length at least $s-1/2-\cos15^\circ>q+0.33$.

Color the vertices of each octagon alternately black and white,
with the inward vertex black.  The path has twelve vertices of
each color and two black endpoints.  The degrees sum to $24$ at
white vertices and $22$ at black vertices.  Since each side
contributes one to both sums, the path has one more white--white
bridge than black--black bridge.  The shortest bridges join white vertices,
and the bridges between inward vertices join black vertices.
Since the path has at least two bridges, it has at least two
white--white bridges and one black--black bridge.  The latter
costs $s-\sqrt3$ in place of a side, an increase of
$s-\sqrt3-a>0.33$.  This proves the lower bound
$21a+2r+q+c=3L_3$.
\end{proof}

The optimal division changes exactly once.  Indeed,
$$
  3(L_3-L_{2+1})=(c-q)-(r-q/2).
$$
The first difference on the right decreases strictly, and the
second increases strictly.  They agree at $s\approx3.67376$,
where both assignments are optimal.  The following values are
rounded to five decimal places.
$$
  \begin{array}{c|rrrr}
  s&3&4&5&6\\ \hline
  L_{2+1}&6.62369&7.70104&8.77839&9.85574\\
  L_3&6.66595&7.68555&8.72400&9.76854
  \end{array}
$$

\notanchor{octtransition}%
Let $s_*$ denote the transition value above.  For $3\le s\le s_*$,
the solo robot can choose a random detour on each side, as in
Figure~\ref{fig:octagons}.  Take the side as the horizontal axis.
Choose $x$ in $[0,a/2]$ and a sign at random.  Move forward with
slope $\pm2/5$, reversing the slope at horizontal distances $x$
and $x+a/2$ from the start.  The two slopes each account for half
the horizontal distance, so the robot reaches the next vertex.
The path has length $a\sqrt{29}/5$ for every choice.
The robot may also take the straight segment.  Between visits to
any vertex it covers eight such paths, even across a lap boundary.
At unit speed the gap is at most
$$
  8a\sqrt{29}/5<6.595<6.623<L_{2+1}.
$$
The pair still attains $L_{2+1}$.  For instance, taking the zigzag
only on laps numbered $1,2,4,8,\ldots$ gives an optimal patrol that
never becomes cyclic.

\subsection{When the three robots must become cyclic}
\label{sec:rigidity}

For $s>s_*$, as in the right panel of Figure~\ref{fig:octagons},
optimality forces all three robots onto a common tour after an
initial interval.  A robot need not follow the tour from time zero.
For example, if a robot starts inside a tour edge, we can instead
have it wait at its next site until its scheduled arrival there.
This preserves every scheduled visit.

\begin{proposition}\label{prop:rigidity}
For the three octagons with $s>s_*$, every optimal patrol in the
Euclidean plane agrees from some time onward with three equally
spaced robots moving at unit speed in the same direction on a
shortest tour of all $25$ sites.
\end{proposition}

\begin{proof}
Write $L=L_3$.  By Section~\ref{sec:octassignments}, a shortest tour has
length $3L$ and no assignment of value at most $L$ uses more than
one team.

The proof has two parts.  First we use the geometry of the octagons
to rule out a change of three directed edges with six distinct
endpoints on a shortest tour.  Then we extract a shortest tour
from the patrol and divide it into three lists of visits, one per
robot.  The geometric argument will rule out a second feasible
way to join the lists.  This forces one robot to reach the first
site of the next list exactly at its deadline.  We can then move
the boundary between the lists and repeat the argument.

\paragraph{How can two shortest tours differ?}
Equality in the lower bound for the tour forces two edges of length
$r$ at $O$, seven sides of each octagon and two bridges of lengths
$q$ and $c$.  Indeed, a diagonal or a longer edge at $O$ gives
strict excess.  So does using only shortest bridges and bridges
between inward vertices, by the degree count.  Every other bridge
has length at least $c$, with equality only for the mixed choice
of endpoints defining $c$, by the projection bound.  Thus all
remaining edges must attain their lower bounds.  Deleting $O$
leaves three consecutive blocks, one for each octagon.
No tour edge contains another site in its interior.  This holds
for sides and for the shortest edges from $O$.  A bridge passing
through another site would have length at least $q+a$ via an
octagon vertex or $2r$ via $O$.  Both exceed $c$, since
$c-q<0.33$ and $2r-q$ increases from a value greater than $0.39$
at $s=3$.

\notanchor{octorder}%
We claim that two shortest directed tours cannot differ by replacing
three edges with six distinct endpoints.  They would traverse each
octagon in the same direction, since reversing direction changes all
seven directed sides.

Write $A,B,C$ for the order of the octagons after $O$.  Consider
first the right panel of Figure~\ref{fig:octagons}, with $A$ at
the lower left, $B$ at the lower right and $C$ at the top.

The tour enters $A$ at its inward vertex.  After traversing seven
sides of $A$, it must leave through one of the two neighbors of
this vertex.  One neighbor faces $B$, the other faces $C$.  In the
direction shown, the exit vertex faces $B$.  From this vertex a
bridge of length $q$ or $c$ can reach only $B$.  Reversing the
direction around $A$ would force the tour to visit $C$ next.

By symmetry, this argument applies to any first octagon.  Thus two
tours that traverse each octagon in the same direction and start
with the same octagon must visit all three octagons in the same
order.  Applying the same argument backward shows that the last
octagon also determines the order.

Consequently, changing the order changes both edges incident to $O$.
For a fixed order, the only choice is which bridge has length $q$.
Switching this choice moves the inward vertex of $B$ from one end
of its block to the other, changing both edges at that vertex.
In either case two changed edges share an endpoint.

\paragraph{Finding a shortest tour in the patrol.}
Apply Lemma~\ref{lem:matching} to the first $H=5L/2$ time units
of an optimal patrol.  Let $\pi(i)$ be the end matched to
start~$i$.  This permutation has a single cycle.  Indeed, the
proof of Proposition~\ref{prop:latest} assigns each site to a
cycle and gives each cycle one robot per subtrajectory.  If two
cycles received sites, the resulting assignment would have value
at most $L$ and multiple teams.  If a cycle received no sites,
we could use one of its robots to split off a singleton without
increasing the value.
Both possibilities contradict Section~\ref{sec:octassignments}.

Thus all three matches are revisits.  The subtrajectories already meet
at sites.  Concatenating them gives a closed walk through all
$25$ sites, and~\eqref{eq:duration} gives
$$
  3L=\tsp(P)\le\text{length of the walk}
  \le\sum_{i=1}^3(b_{\pi(i)}-a_i)\le 3L.
$$
In particular, $b_{\pi(i)}=a_i+L$ for every $i$.  Choose one
occurrence of each site and shortcut between successive occurrences
in cyclic order.  Equality throughout forces the time between each
two chosen occurrences to equal their Euclidean distance.  Thus the
walk runs straight at unit speed between them.  Since no edge of
a shortest tour contains an intermediate site, each site occurs
exactly once around the walk.

\notanchor{lists}%
We form one list per robot.  Stop robot~$i$'s history at time $b_i$
and list its visits in
$(a_i,b_i]$ in time order.  At a common endpoint we keep the end
of one subtrajectory and omit the start of the next.  The visit
we keep is exactly $L$ later in the original patrol.

As we extend the histories, we maintain three nonempty lists that
partition the shortest tour into consecutive blocks.  Each site
appears once, with its latest visit time in the recorded histories.
This holds initially because every subtrajectory ends at a site
and Lemma~\ref{lem:matching} retains every marked visit.  We omitted
only the earlier copies of the common endpoints.

\notanchor{listends}%
Write $F_i,E_i$ for the first and last sites of list~$i$ and
$u_i,v_i$ for their visit times.  Robot~$i$'s history ends at
$E_i$ at time $v_i$.  Within a list, successive time differences
equal the distances traveled.  Across a list boundary, the robot
at the end of one list can just meet the deadline at the start
of the next.  More precisely, if list~$j$ immediately precedes
list~$i$ on the tour, we maintain
\begin{equation}\label{eq:rigidjoin}
  v_j+d(E_j,F_i)=u_i+L.
\end{equation}
Initially $E_j=f_i(a_i)$ and $v_j=b_j=a_i+L$.  The first edge of
subtrajectory~$i$ takes $u_i-a_i=d(E_j,F_i)$ time units, proving the
equation even if list $i$ has only one entry.

\notanchor{arrows}%
We use arrows to record which deadlines each robot can meet.
Draw an arrow $j\to i$ from the end of list~$j$ to the start of
list~$i$ if robot~$j$ can reach $F_i$ by its deadline, that is, if
$$
  v_j+d(E_j,F_i)\le u_i+L.
$$
The three joins on our tour form a perfect matching of ends to
starts by~\eqref{eq:rigidjoin}.  Other arrows may also be feasible.

For the example in Figure~\ref{fig:visit-lists}, the following table
gives the slack $u_i+L-v_j-d(E_j,F_i)$ for each possible connection
from $E_j$ to $F_i$, rounded to three decimal places.  An arrow
exists exactly when the slack is nonnegative.
$$
  \begin{array}{c|rrr}
  & F_2 & F_1 & F_3\\ \hline
  E_1 & \mathbf{0} & 1.563 & -0.502\\
  E_3 & -0.702 & \mathbf{0} & 0.005\\
  E_2 & -5.942 & -5.347 & \mathbf{0}
  \end{array}
$$
The three zero entries correspond to the solid arrows in
Figure~\ref{fig:visit-lists}.  The two positive entries correspond
to the dashed arrows.  Only robot~1 can reach $F_2$ in time.

\begin{figure}[htbp]
\centering
\includegraphics{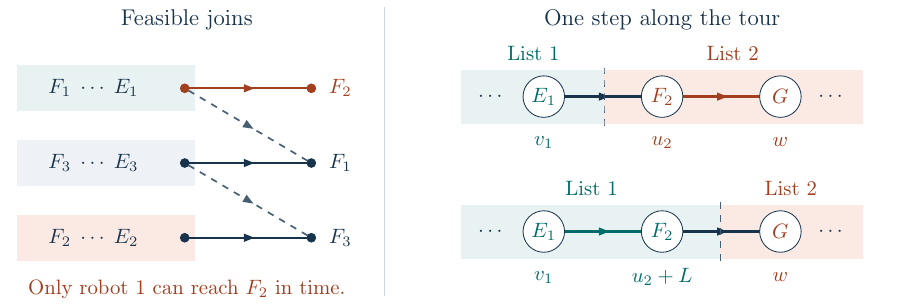}
\caption{Follow the tour for $s=4$ in Figure~\ref{fig:octagons},
numbering the sites from $0$ at $O$.  The three lists start at
sites $1$, $9$ and $20$.  The solid arrows on the left form the
unique perfect matching.  On the right, robot~1 reaches $F_2$ at
$u_2+L$.  The next visit in list~2, to $G$ at time $w$, becomes
its first entry.}
\label{fig:visit-lists}
\end{figure}

\paragraph{Why the matching is unique.}
Consider any perfect matching.  Summing its inequalities around a
cycle of $h$ lists gives a tour of length at most $hL$.  Indeed,
each list contributes its length $v_i-u_i$ and each arrow contributes
the length of its join.  Giving each cycle one robot per list yields
an assignment of value at most $L$.  Since each list is nonempty,
multiple cycles would give multiple teams.  Hence the matching is
a three-cycle and its tour has length exactly $3L$.

There cannot be two perfect matchings.  They would be the two
opposite three-cycles, so all six arrows between distinct lists
would exist.  An arrow $i\to i$ would then form a perfect matching
with the two-cycle on the other lists.  Thus no such arrow exists.
In particular, no list is a singleton, since then $E_i=F_i$ and
$v_i=u_i$.  Switching matchings would therefore replace three
edges with six distinct endpoints on a shortest tour, which the
geometry of the octagons rules out.

By uniqueness, some start~$F_i$ has just one incoming arrow,
say from $E_j$.
Otherwise, from any start we could follow an unmatched arrow
backward to an end and its matched arrow forward to another
start.  Repeating this step would produce an alternating
cycle.  Exchanging matched and unmatched arrows on that cycle
would give a second perfect matching.  Also, list~$i$ has at least
two entries, since a singleton would allow an arrow from $E_i$
as well.

The latest recorded visit to $F_i$ is at $u_i$.  The infinite
patrol must visit it again in $(u_i,u_i+L]$, since otherwise
closedness would leave a gap longer than $L$.
That visit lies beyond its robot's recorded history.  The speed
bound therefore gives an incoming arrow to $F_i$ from that robot.
Only robot~$j$ has such an arrow.  By~\eqref{eq:rigidjoin} it
must travel straight from $E_j$ to $F_i$ at unit speed and arrive
exactly at $u_i+L$.

\notanchor{listnext}%
After this forced move, delete the visit to $F_i$ at time $u_i$
from the front of list~$i$
and append the visit at time $u_i+L$ to list~$j$.  This moves the
boundary by one edge on the same tour, as on the right of
Figure~\ref{fig:visit-lists}.  Both lists remain nonempty.
Let $G$ be the new first site of list~$i$ and $w$ its visit time.
The old first edge of that list now joins the lists, and
$$
  (u_i+L)+d(F_i,G)=(u_i+L)+(w-u_i)=w+L.
$$
The other two equations are unchanged.  The latest visits are
still precisely the listed ones, since the new segment of robot
$j$'s history contains no intermediate site.

We can repeat this step indefinitely.  Why must every robot move
infinitely often?  Each list has bounded size,
so a list receiving infinitely many entries must also give up
infinitely many.  Transfers follow a fixed three-cycle, so all
three robots make infinitely many forced moves.  Each move takes
at least the minimum distance between distinct sites.  Thus the
forced moves determine each robot's motion for all time after
its initial recorded endpoint.  Including the original subtrajectories,
robot~$i$ follows the directed tour at unit speed from time $a_i$
onward.  For $j=\pi(i)$ we have $f_j(b_j)=f_i(a_i)$ and
$b_j=a_i+L$.  Hence $f_j(t+L)=f_i(t)$ for every $t\ge a_i$.
After $\max_i a_i$ the three robots are therefore equally spaced
on a tour of length $3L$.
\end{proof}

\section[Unions of blocks]{Which unions of blocks must be considered?}
\label{sec:mst}

\notanchor{mst}%
Afshani et~al.\ form blocks by deleting long edges of a minimum
spanning tree (MST).  Their separation argument lets us keep each
block together in a near-optimal assignment.  Restoring deleted
edges generates only groups connected in the tree.  The following
example shows why we may need disconnected groups even when we
compute the tours exactly.

\subsection{A four-site example}

\begin{figure}[htbp]
\centering
\includegraphics{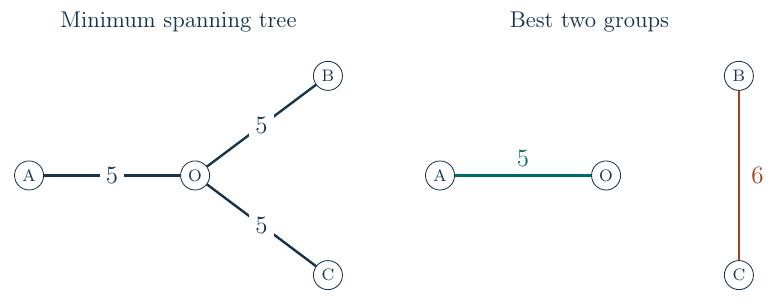}
\caption{The pair $\{B,C\}$ is disconnected in the star.
Restoring star edges can connect $B$ to $C$ only by also including $O$.
Each segment on the right is traversed in both directions.}
\label{fig:mst}
\end{figure}

\notanchor{star}%
Take $k=2$ and the Euclidean sites
$$
  O=(0,0),\qquad A=(-5,0),\qquad B=(4,3),\qquad C=(4,-3).
$$
The three distances from $O$ are five.
The other distances are $BC=6$ and $AB=AC=3\sqrt{10}$.
The unique MST is the star centered at $O$ (Figure~\ref{fig:mst}).

The partition $\{O,A\}\mid\{B,C\}$ has value $\max\{10,12\}=12$.
Each of the other two partitions into pairs has value $6\sqrt{10}$.
With a singleton and a triple, the triple has perimeter at least
$5+5+6=16$.
With both robots together, the shortest tour has length $10+6+3\sqrt{10}$,
since a tour uses two spokes and two edges among the leaves, and the two
shortest leaf edges can be used together.
Its quotient is $8+\tfrac32\sqrt{10}>12$.

Thus $L^*=12$.  Take $\eps=1/20$ and suppose we compute tours exactly.
The threshold of Afshani et~al.\ is $\eps L^*/k=0.3$, so all four
blocks are singletons.
With two robots we can form at most two groups.  Restoring edges of the
star therefore leaves either a singleton and a triple or the entire
star.  The best of these choices gives
$$
  8+\tfrac32\sqrt{10}\approx 12.743
  >12.6=(1+\eps)L^*.
$$
The pair $\{B,C\}$ illustrates the distinction.  Its two sites can share
a tour even though the path between them in the MST passes through $O$.

\subsection{Using an MST to obtain the blocks}

As in Section~\ref{sec:blocks}, assume $k<n$ and $0<\delta\le1$.
An alternative to Lemma~\ref{lem:blocks} is to delete the $q-1$ longest
MST edges, where $q=\min\{n,\lceil 2k/\delta\rceil\}$.
To prove that this works, let $\rho=\delta L^*/2$ and first consider
deleting just the edges longer than $\rho$.
Points in different remaining components have distance greater than
$\rho$.
Otherwise an edge of length at most $\rho$ between them could replace a
longer edge on their tree path and decrease the tree weight.

Choose one representative per component.
The representatives are pairwise farther apart than $\rho$, so
Lemma~\ref{lem:blockpacking} gives fewer than $2k/\delta$
representatives.
In particular, there are at most $q$ components.
Deleting the $q-1$ longest edges therefore removes all edges longer than
$\rho$.  Any further
deletions, including ties at $\rho$, only split components into
smaller trees whose edges still have length at most $\rho$.
Lemma~\ref{lem:merge} and recurrence~\eqref{eq:dp} apply without
any restriction on which blocks can be grouped together.

For $0<\eps\le1$, taking $\delta=\eps$ gives the $(1+\eps)\gamma$
approximation guarantee of Afshani
et~al.~\citep[Theorem~9]{AfshaniBBGLNRSWY2022}.
After computing the MST and selecting the blocks,
we use at most $2^q-1$ calls to a deterministic tour algorithm,
one per nonempty union.  The total time for this step is
$2^{O(k/\eps)}(n+T_\gamma(n))$.

Afshani et~al.\ state a bound of $(O(k/\eps))^k T_\gamma(n)$
after computing the minimum spanning tree.  For fixed~$k$, the
factor multiplying $T_\gamma(n)$ is polynomial in $1/\eps$.
Our enumeration takes exponential time in $1/\eps$.  The example
rules out only the strategy of restoring tree edges.  Can another
algorithm attain their stated bound with the same guarantee?

\section[Compact sets]{From finite samples to compact sets}
\label{sec:compactproof}

\begin{proof}[Proof of Theorem~\ref{thm:compact}]
\notanchor{compactD}%
Let $D$ be the supremum of the finite optima in the theorem.
Any patrol of $K$ also covers each finite sample, so $D\le\OPT_k(K)$.
If $D=\infty$ this proves equality.  Suppose $D<\infty$.

Shortest paths between the same sites may vary across samples.
We therefore record only each site's team and its position on
the team's tour.

\notanchor{samples}%
Choose increasing nonempty finite sets $F_n\subseteq K$ with dense
union $E$.  For example, at step $n$ add the centers in $K$ of
finitely many balls of radius $1/n$ covering $K$.
For each $F_n$, choose an assignment attaining the minimum
in~\eqref{eq:cyc}.  By Theorem~\ref{thm:main}, its value is
$\OPT_k(F_n)\le D$.  Number the teams in each assignment and
choose a shortest tour for each group.  There are only finitely
many lists of positive team sizes summing to $k$.  Pass to a
subsequence on which the list $m_1,\ldots,m_r$ is fixed.

\notanchor{circle}%
Parametrize each tour at constant speed on the circle $C$ of
circumference one, with distance $d_C$ given by the shorter arc.
The tour of team $j$ has length at most $m_jD$.  Consequently the
distance between two sites on it is at most $m_jD$ times the
distance between their parameters.  This holds for constant tours
as well.

\notanchor{parameters}%
For each $x\in E$, record its team and one visit parameter in
every sample containing $x$.  The team index has finitely many
values and $C$ is compact, so some subsequence fixes the team and
makes the parameter converge.  Repeat for each site in an
enumeration of $E$.  A diagonal subsequence gives every $x\in E$
an eventually constant team $j(x)$ and a limiting parameter $t(x)$.
For finite $E$ finitely many extractions suffice.

We now construct a closed curve for each team.  Fix a team~$j$.
For any $x,y\in E$ with $j(x)=j(y)=j$, passing to
the limit in the distance bound gives
$$
  d(x,y)\le m_jD\,d_C(t(x),t(y)).
$$
\notanchor{closure}%
Thus $t(x)\mapsto x$ defines a single-valued $m_jD$-Lipschitz map
on the recorded parameters of team $j$.  If there are none, set
its robots aside.  Otherwise extend the map to the closure $A_j$
of these parameters in $C$.  This is possible since $K$ is complete.

On each complementary arc of $A_j$, join the endpoint images by a
constant-speed shortest path in $X$.  If $A_j$ is a singleton,
use a constant curve.  Each added path has speed at most $m_jD$
since the circle distance between the endpoints is at most the
arc length.  To check the bound globally, take a shortest arc
between any two parameters.  If it misses $A_j$, it lies on one
added path.  Otherwise split it at its first and last points in
$A_j$.  Use the path bounds on the outer parts and the Lipschitz
bound on $A_j$ between the split points.  Adding these three
bounds proves that the whole curve is $m_jD$-Lipschitz.

Each curve therefore has length at most $m_jD$.  The union of
their images is a finite union of compact sets containing $E$,
so it contains $K$.  On every curve of positive length, let its
team move at unit speed at equal intervals of arc length.  Each
point then has latency at most $D$, including the initial wait.
Station a team on each constant curve and distribute any robots
set aside among the teams.  This proves $\OPT_k(K)\le D$ and
attainment, including when $D=0$.
\end{proof}

\end{document}